\documentclass[superscriptaddress,aps,pra,preprint]{revtex4-2}
\usepackage{graphicx}
\usepackage{booktabs}
\usepackage{amsmath,amssymb,bm}
\setcitestyle{super,comma,sort&compress,open={},close={}}

\begin{document}

\title{Deterministic multiferroics via Higgs-like trilinear coupling}

\author{Jiawei Huang}
\affiliation{Department of Physics, The Hong Kong University of Science and Technology, Hong Kong SAR, China}

\author{Yifan Gao}
\affiliation{Department of Physics, The Hong Kong University of Science and Technology, Hong Kong SAR, China}

\author{Fei Yang}
\affiliation{Department of Physics, The Hong Kong University of Science and Technology, Hong Kong SAR, China}

\author{Runzhang Xu}
\affiliation{Department of Physics, The Hong Kong University of Science and Technology, Hong Kong SAR, China}

\author{Sang-Wook Cheong}
\affiliation{Keck Center for Quantum Magnetism and Department of Physics and Astronomy, Rutgers University, Piscataway, New Jersey 08854, United States of America}
\affiliation{Center for Quantum Science and Technology and Department of Physics, National Tsing Hua University, Hsinchu 30013, Taiwan}

\author{Wenhui Duan}
\affiliation{State Key Laboratory of Low Dimensional Quantum Physics, Department of Physics, Tsinghua University, Beijing, 100084, China}
\affiliation{Chen-Ning Yang Institute for Advanced Study, Tsinghua University, Beijing 100084, China}

\author{Junwei Liu}
\email{liuj@ust.hk}
\affiliation{Department of Physics, The Hong Kong University of Science and Technology, Hong Kong SAR, China}
\affiliation{IAS Center for Quantum Matter, Hong Kong University of Science and Technology, Hong Kong SAR, China}

\begin{abstract}

In multiferroics, deterministically reversing spins with electric fields or strain, and vice versa, requires locking the relative signs of magnetization and real-space ferroic orders, yet symmetry strictly forbids their bilinear coupling even when they share a microscopic origin.
Here, inspired by the Higgs mechanism, we propose a symmetry-compensation principle and identify antiferromagnetic (AFM) order as the essential mediator.
The dual transformation property of AFM order under time reversal and crystal pairing symmetries converts the forbidden bilinear into a sign-locking trilinear invariant and establishes a predictive correspondence between AFM orders and their allowed ferroic channels.
This Higgs-like mechanism separates order coexistence from deterministic control, and further reveals an unexpected field-activated latent regime beyond conventional multiferroicity.
Combining a systematic analysis spanning all 122 magnetic point groups with Landau theory and first-principles calculations, we identify 173 trilinear invariants and 1,236 magnetic–polarization/strain combinations for deterministic control, and explicitly demonstrate concrete coupling pathways in two-dimensional altermagnets and conventional AFMs.
Together, our findings establish a universal route to converting AFMs into deterministically controllable multiferroics for advanced spintronics.

\end{abstract}

\maketitle

\newpage

The interplay of collective orders, such as spin, charge and lattice, enables cross-control between distinct degrees of freedom, opening new avenues for both fundamental physics and technological applications~\cite{spaldin2005renaissance,eerenstein2006multiferroic,dong2015multiferroic,spaldin2019advances}.
However, such cross-control is not necessarily deterministic.
While one order may induce another, reliable switching applications~\cite{lottermoser2004magnetic,heron2014deterministic,han2024electrical} require coexisting orders with locked relative signs, such that selecting the state of one uniquely determines the other.
This requirement exposes a foundational obstruction in multiferroics, where deterministic control between magnetic and real-space ferroic orders is desired but usually forbidden by symmetry~\cite{fiebig2005revival,fiebig2016evolution,dong2019magnetoelectricity}.
According to Neumann’s principle~\cite{neumann1885vorlesungen,fiebig2005revival}, magnetization $\boldsymbol{M}$, which is odd under time reversal $\mathcal{T}$, cannot couple bilinearly to a $\mathcal{T}$-even real-space order $\boldsymbol{\Phi}$, such as polarization $\boldsymbol{P}$ or strain $\boldsymbol{\varepsilon}$.
Although symmetry-allowed even-power couplings, such as $\boldsymbol{M}^2\boldsymbol{\Phi}^2$, can stabilize coexistence, they remain thermodynamically invariant under reversal of either order, failing to lock their relative signs (Fig.~\ref{illustration}a, left).
Consequently, even when multiple ferroic orders arise from the same microscopic origin, as emphasized in the conventional Type-II paradigm~\cite{cheong2007twist,khomskii2009classifying,tokura2014spinorigin,xiang2013unified}, such a common origin does not necessarily bypass the symmetry obstruction to deterministic control.

A paradigmatic route around such an obstruction due to certain symmetries is provided by the Anderson--Higgs mechanism in the Standard Model of particle physics~\cite{anderson1963plasmons,englert1964broken,higgs1964broken,weinberg1967leptons}, where electroweak gauge symmetry forbids a bare fermion mass bilinear.
To bypass this symmetry prohibition, the Higgs field is introduced as a mediating degree of freedom that carries the exact quantum numbers required to form a gauge-invariant Yukawa vertex.
Once the Higgs field spontaneously condenses, this symmetry-allowed trilinear interaction dynamically reduces to an effective fermion mass bilinear~\cite{weinberg1967leptons}.
Here, motivated by this construction, we establish a more general principle
of \emph{symmetry compensation}: (1) a symmetry-forbidden bilinear coupling between two fields can be promoted to a symmetry-allowed trilinear invariant via a third mediating field; and (2) the symmetry mismatch between the two fields directly prescribes the representation required of that mediator.

Applying this principle to discrete crystalline symmetries in multiferroics, we identify antiferromagnetic (AFM) order as the essential mediator of the trilinear coupling required for deterministic control.
Represented by the N\'eel vector $\boldsymbol{N}$, AFM order transforms nontrivially under both $\mathcal{T}$ and specific crystal pairing symmetry $\mathcal{C}$~\cite{ma2021multifunctional,hu2025catalog}.
This dual character establishes a predictive correspondence between pairing symmetry $\mathcal{C}$ and the emergent multiferroic response: rotational or mirror pairing in altermagnets (AMs)~\cite{smejkal2022beyond,smejkal2022landscape,liu2022spingroup,song2025altermagnets} yields trilinear magnetoelastic coupling; whereas spatial inversion pairing in conventional AFMs (cAFMs) enables trilinear magnetoelectric coupling.
Across all 122 magnetic point groups, we identify 173 trilinear invariants and 1,236 magnetic–structural combinations, mapping AFM parent symmetries onto structural distortions and emergent magnetization.
Using generalized Landau theory, we demonstrate how this trilinear interaction reshapes the free-energy landscape to lock relative ferroic signs, establishing a classification by actual control capacity: mere coexistence (Type-C) and deterministic control (Type-D).
We further uncover a field-activated latent regime (Type-L) in non-multiferroic parent phases, where external fields can effectively amplify trilinear coupling to induce and lock missing orders with nontrivial responses.
First-principles calculations confirm these magnetoelastic and magnetoelectric pathways in AM Cr$_2$PAsO and cAFM Fe$_2$Se$_3$, respectively. Together, these results recast AFM order as a symmetry-compensating field, establishing a universal framework for deterministic spintronics.

\subsection*{AFM-mediated Trilinear Multiferroics}

To understand how a symmetry-forbidden interaction can dynamically emerge, we recall the Anderson--Higgs mechanism in the Standard Model, which illustrates fermion mass generation via spontaneous symmetry breaking~\cite{anderson1963plasmons,englert1964broken,higgs1964broken,weinberg1967leptons}.
Under the electroweak gauge group $SU(2)_L\times U(1)_Y$, left-handed fermions $\psi_L$ transform as weak-isospin doublets, whereas right-handed fermions $\psi_R$ transform as singlets with distinct hypercharges.
Because of their distinct weak-isospin representations and hypercharges, a bare mass bilinear $\bar{\psi}_L\psi_R$ is strictly forbidden.
The Higgs mechanism resolves this obstruction by introducing a scalar doublet $\phi$ carrying the complementary gauge quantum numbers, which restores gauge invariance through the trilinear Yukawa vertex
$$\mathcal{L}_{\mathrm{Yukawa}} = -g \bar{\psi}_L \phi \psi_R$$
with $g$ being the coupling coefficient. Once $\phi$ acquires a finite vacuum expectation value, electroweak symmetry is broken and the Yukawa vertex is converted into a fermion mass~\cite{weinberg1967leptons}.

Although the full Higgs mechanism relies on continuous gauge symmetry and the associated absorption of Goldstone modes~\cite{anderson1963plasmons,englert1964broken,higgs1964broken}, the underlying symmetry compensation principle requires only representation matching and thus extends naturally to discrete crystalline symmetries. Unlike the Yukawa interaction, which couples the left- and right-handed components of the same fermion, this principle can bridge distinct collective orders across different physical sectors through symmetry-allowed interactions~\cite{bousquet2008improper,benedek2011hybrid}. More specifically, in multiferroics, consider magnetization $\boldsymbol{M}$ and a real-space ferroic order $\boldsymbol{\Phi}$, transforming under representations $\Gamma_M$ and $\Gamma_\Phi$, respectively.
Their opposite time-reversal parities forbid a direct bilinear invariant,
\begin{equation}
\Gamma_M\otimes\Gamma_\Phi
\not\supset\mathbf{1},
\label{eq:forbidden_bilinear}
\end{equation}
where $\mathbf{1}$ denotes the identity representation.  Symmetry compensation requires a third order $\boldsymbol{X}$, transforming under $\Gamma_X$, such that
\begin{equation}
\Gamma_M\otimes\Gamma_\Phi\otimes\Gamma_X
\supset\mathbf{1}.
\label{eq:allowed_trilinear}
\end{equation}
Equations~\ref{eq:forbidden_bilinear} and \ref{eq:allowed_trilinear} directly prescribe the symmetry requirements (see Table~\ref{tab:selection_rule_table} and supplementary information, SI, Sect.~I) of the mediating order $\boldsymbol{X}$: its $\mathcal{T}$-odd parity demands magnetic ordering to compensate $\boldsymbol{M}$, whereas its nontrivial crystalline representation, required to match $\boldsymbol{\Phi}$, strictly enforces a vanishing net magnetization.

\begin{figure*}[hptb]
\centering
\includegraphics[width=15cm]{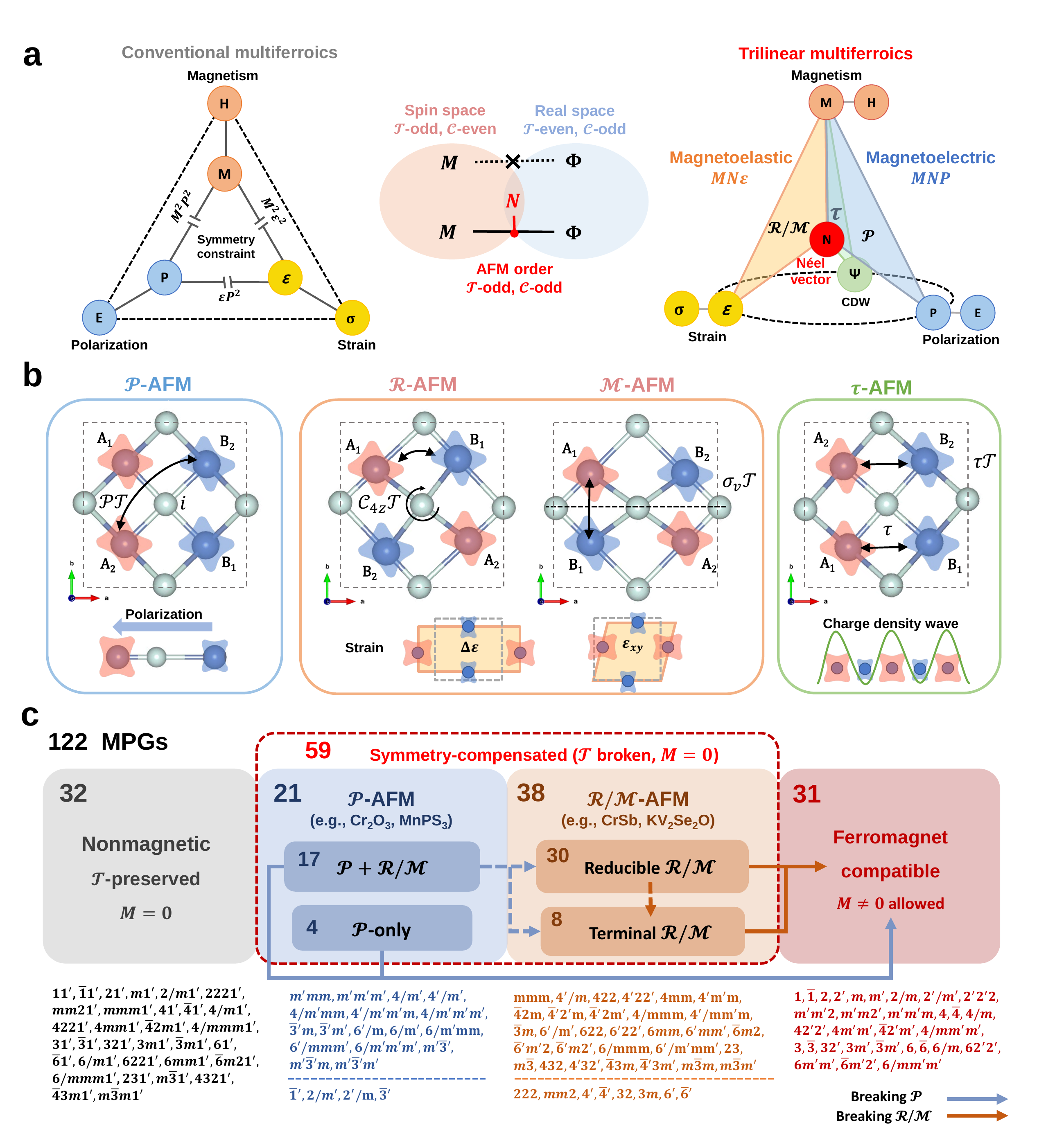}
 \caption{Symmetry compensation in trilinear multiferroics.
\textbf{a},
Symmetry constraints in conventional multiferroics (left), symmetry compensation mediated by AFM N\'eel order $\boldsymbol{N}$ (middle), and the resulting trilinear coupling channels (right).
\textbf{b},
Representative two-sublattice AFM pairing symmetries: $\mathcal{P}$-AFMs coupled to polarization, $\mathcal{R}/\mathcal{M}$-AFMs coupled to strain, and $\boldsymbol{\tau}$-AFMs coupled to spatially modulated charge density waves.
\textbf{c}, Classification of all 122 magnetic point groups (MPGs). The dashed box highlights 59 symmetry-compensated AFM MPGs
(21 $\mathcal{P}$-paired and 38 $\mathcal{R}/\mathcal{M}$-paired), with blue and orange arrows tracing symmetry-breaking pathways to $\boldsymbol{M\neq0}$.
}
 \label{illustration}
 \end{figure*}

\begin{table*}[htbp]
\centering
\renewcommand{\arraystretch}{1}
\caption{\textbf{Symmetry representations and selection rules for linear coupling.}
Transformation properties of the relevant fields and their products under time reversal $\mathcal{T}$ and crystal pairing symmetry $\mathcal{C}$, with $p_{\mathcal{T}}$ and $\chi_{\mathcal{C}}$ being the symmetry eigenvalues. The spin representations $\mathbf{3}$ (vector) and $\mathbf{1}$ (scalar) apply without spin--orbit coupling (SOC);
with SOC or additional crystal symmetries, the complete transformation and magnetic point-group constraints must be satisfied (SI, Sect. II).}
\label{tab:selection_rule_table}

\begin{tabular}{p{3.5cm}|p{1.5cm}p{1.5cm}p{1.5cm}|p{3.0cm}p{3.0cm}}
\hline
\hline
Field/Product
& $M_i$
& $\Phi_j$
& $X_k$
& $M_i\Phi_j$
& $M_i\Phi_jX_k$
\\
\hline
$p_{\mathcal{T}}$
& $-1$
& $+1$
& $-1$
& $-1$
& $+1$
\\
$\chi_{\mathcal{C}}$
& $+1$
& $-1$
& $-1$
& $-1$
& $+1$
\\
Spin rep.
& $\mathbf{3}$
& $\mathbf{1}$
& $\mathbf{3}$
& $\mathbf{3}\otimes\mathbf{1}
=\mathbf{3}$
& $\mathbf{3}\otimes\mathbf{3}
\supset\mathbf{1}$
\\
\hline
Invariance
& --
& --
& --
& False
& True
\\
\hline
\hline
\end{tabular}
\end{table*}

Together, these requirements define a long-range magnetic state with compensated net magnetization, which, by definition, uniquely identifies $\boldsymbol{X}$ as AFM order.
To concretely illustrate this principle, we consider a collinear two-sublattice AFM represented by the N\'eel vector $\boldsymbol{N}=\boldsymbol{M}_A-\boldsymbol{M}_B$, where $\boldsymbol{M}_A$ and $\boldsymbol{M}_B$ denote the magnetizations of sublattices. These opposite magnetic moments are strictly compensated by the crystal pairing symmetry $\mathcal{C}$~\cite{ma2021multifunctional,hu2025catalog,zhang2025crystal,zhou2025manipulation}.
Specifically, $\mathcal{C}$ can be organized into four representative classes: rotations $\mathcal{R}$, mirrors $\mathcal{M}$, inversion $\mathcal{P}$, and translations $\boldsymbol{\tau}$.
Since $\mathcal C$ only exchanges the sublattices without reversing the selected spin component, $\boldsymbol{N}$ is odd under both $\mathcal{T}$ and $\mathcal{C}$, whereas the uniform magnetization $\boldsymbol{M}=\boldsymbol{M}_A+\boldsymbol{M}_B$ is $\mathcal{T}$-odd and $\mathcal{C}$-even. When $\boldsymbol{\Phi}$ transforms nontrivially under $\mathcal{C}$, AFM order therefore supplies the missing symmetry character, completing the forbidden bilinear into a trilinear invariant with a general form
\begin{equation}
\mathcal{L}_{\mathrm{trilinear}}
=
\sum_{ijk}
\lambda_{ijk}M_iN_j\Phi_k,
\label{eq:general_trilinear}
\end{equation}
where $\lambda_{ijk}$ denotes the coupling tensor.
For a single active scalar channel at zero field, the trilinear term favors nonzero amplitudes to minimize the total energy, satisfying $$\operatorname{sgn}(M_iN_j\Phi_k)=-\operatorname{sgn}(\lambda_{ijk}),$$
thereby strictly locking the relative signs of the coupled orders, providing the basis for deterministic switching.

With the trilinear coupling established, spontaneous breaking of all protecting crystal pairing symmetries $\mathcal{C}$ lifts magnetic compensation, allowing $\boldsymbol{M}$ and $\boldsymbol{\Phi}$ to emerge simultaneously (Fig.~\ref{illustration}a, right). Specifically, in $\mathcal{R}/\mathcal{M}$-paired AFMs (characteristic of AMs), symmetry-adapted strain components share the crystalline character of the AFM order to enable trilinear magnetoelastic coupling; in $\mathcal{P}$-paired AFMs, $\mathcal{P}$-odd polarization $\boldsymbol{P}$ enables magnetoelectric coupling; whereas in $\boldsymbol{\tau}$-paired AFMs, wave-vector matching restricts coupling to spatially modulated orders such as charge-density waves (CDWs) rather than homogeneous distortions (Fig.~\ref{illustration}b).
To establish the generality of symmetry compensation and guide materials discovery, we systematically classify all 122 magnetic point groups (MPGs; Fig.~\ref{illustration}c), focusing on $\mathcal{P}$- and $\mathcal{R}/\mathcal{M}$-AFMs while leaving $\boldsymbol{\tau}$-compensated systems to future magnetic-space-group-level studies.
Classified by $\mathcal{T}$ and $\boldsymbol{M}$, the 122 MPGs comprise 32 non-magnetic ($\mathcal{T}$-preserving) groups, 31 ferromagnet-compatible ($\boldsymbol{M}\neq 0$) groups and 59 $\mathcal{T}$-breaking groups where crystal pairing symmetries enforce $\boldsymbol{M}=0$, defined as symmetry-compensated AFM parents.
While these AFM parents can be protected by multiple symmetries simultaneously, $\mathcal{PT}$ symmetry alone strictly guarantees momentum-space spin degeneracy, thereby further partitioning the 59 groups into 21 $\mathcal{PT}$-preserving ($\mathcal{P}$-AFM, e.g., Cr$_2$O$_3$~\cite{He2010Cr2O3}, MnPS$_3$~\cite{Chu2020MnPS3}) and 38 $\mathcal{PT}$-breaking ($\mathcal{R}/\mathcal{M}$-AFM, e.g., KV$_2$Se$_2$O~\cite{zhang2025crystal}, CrSb~\cite{zhou2025manipulation}) groups.

Crucially, since generating $\boldsymbol{M}\neq 0$ requires lifting all compensating symmetries, we resolve both $\mathcal{P}$- and $\mathcal{R}/\mathcal{M}$-AFMs by their response to spontaneous symmetry lowering. In 21 $\mathcal{P}$-compensated MPGs, breaking $\mathcal{P}$ directly yields $\boldsymbol{M}\neq 0$ in the 4 $\mathcal{P}$-only groups, whereas in the 17 $\mathcal{P}+\mathcal{R}/\mathcal{M}$ groups, surviving rotational or mirror symmetries can preserve $\boldsymbol{M}=0$ in an intermediate, spin-split $\mathcal{R}/\mathcal{M}$-AFM phase. Likewise, in 38 $\mathcal{R}/\mathcal{M}$-compensated MPGs, symmetry lowering immediately induces $\boldsymbol{M}\neq 0$ in the 8 terminal $\mathcal{R}/\mathcal{M}$ groups, whereas the 30 reducible $\mathcal{R}/\mathcal{M}$ groups retain compensated subgroups supporting direct or multistep routes to $\boldsymbol{M}\neq 0$. Evaluating all homogeneous trilinear couplings across this hierarchy identifies 173 independent invariants (91 magnetoelastic and 82 magnetoelectric) across 1,236 magnetic--structural combinations (Extended Data Table~\ref{ed:mpg} and SI, Sect.~II), providing a lookup map from the parent symmetry and magnetic representation to candidate distortions, intermediate phases, and allowed magnetization directions.

\subsection*{Trilinear Coupling and Control-based Classification}

To explore how the trilinear coupling reconstructs the thermodynamic landscape of the entangled order parameters (OPs), we exemplify the two coupling sectors using two theoretically predicted and experimentally realized 2D prototypes: monolayer V$_2$Se$_2$O, a canonical 2D AM (point group $D_{4h}$), and monolayer In$_2$Se$_3$, whose centrosymmetric $\beta$-phase (point group $D_{3d}$) spontaneously breaks inversion to form the out-of-plane ferroelectric $\alpha$-phase~\cite{Ding17p14956,Zhou17p5508}. Focusing on out-of-plane collinear spins, these parent lattices realize the compensated MPGs $4'/mm'm$ and $\bar{3}'m'$ (Fig.~\ref{illustration}c, bottom), where normal strain $\Delta\varepsilon = \varepsilon_{xx} - \varepsilon_{yy}$ drives $4'/mm'm \rightarrow m'm'm$ via $M_z N_z \Delta\varepsilon$ and out-of-plane polarization $P_z$ drives $\bar{3}'m' \rightarrow 3m'$ via $M_z N_z P_z$ (SI, Sect.~III). Despite their distinct pairing symmetries and ferroic channels, both couplings reduce to the identical scalar form $\lambda M N \Phi$ ($\Phi = \Delta\varepsilon$ or $P_z$), unified under the fourth-order Landau free energy:
\begin{equation}
\begin{aligned}
F(M, N, \Phi) &= \alpha_M M^2 + \beta_M M^4 +\alpha_N N^2 + \beta_N N^4+\alpha_\Phi \Phi^2 + \beta_\Phi \Phi^4\ \\
&\quad + \gamma_{MN} M^2 N^2+\gamma_{M\Phi} M^2 \Phi^2 + \gamma_{N\Phi} N^2 \Phi^2 \\
&\quad+ \lambda MN \Phi - M H - \Phi f_\Phi.
\end{aligned}
\label{Landau}
\end{equation}
Here, $H$ and $f_\Phi$ (stress $\sigma$ or electric field $E$) are the external fields conjugate to $M$ and $\Phi$, respectively.
The temperature ($T$)-dependent quadratic coefficients $\alpha_i = a_i(T - T_c^i)$ ($i = M, N, \Phi$) govern bare ferroic instabilities, $\beta_i > 0$ ensures global stability, and $\gamma_{ij}$ describes biquadratic couplings.
The trilinear $M N \Phi$ term serves as the critical term that enforces the sign-locking among various OPs. To isolate the essential role of the sign-locking $\lambda MN\Phi$ vertex, we adopt the minimal model with $\gamma_{ij} = 0$ (see SI, Sect. IV for $\gamma_{ij}\neq 0$).

\begin{figure*}[tb]
\centering
\includegraphics[width=15cm]{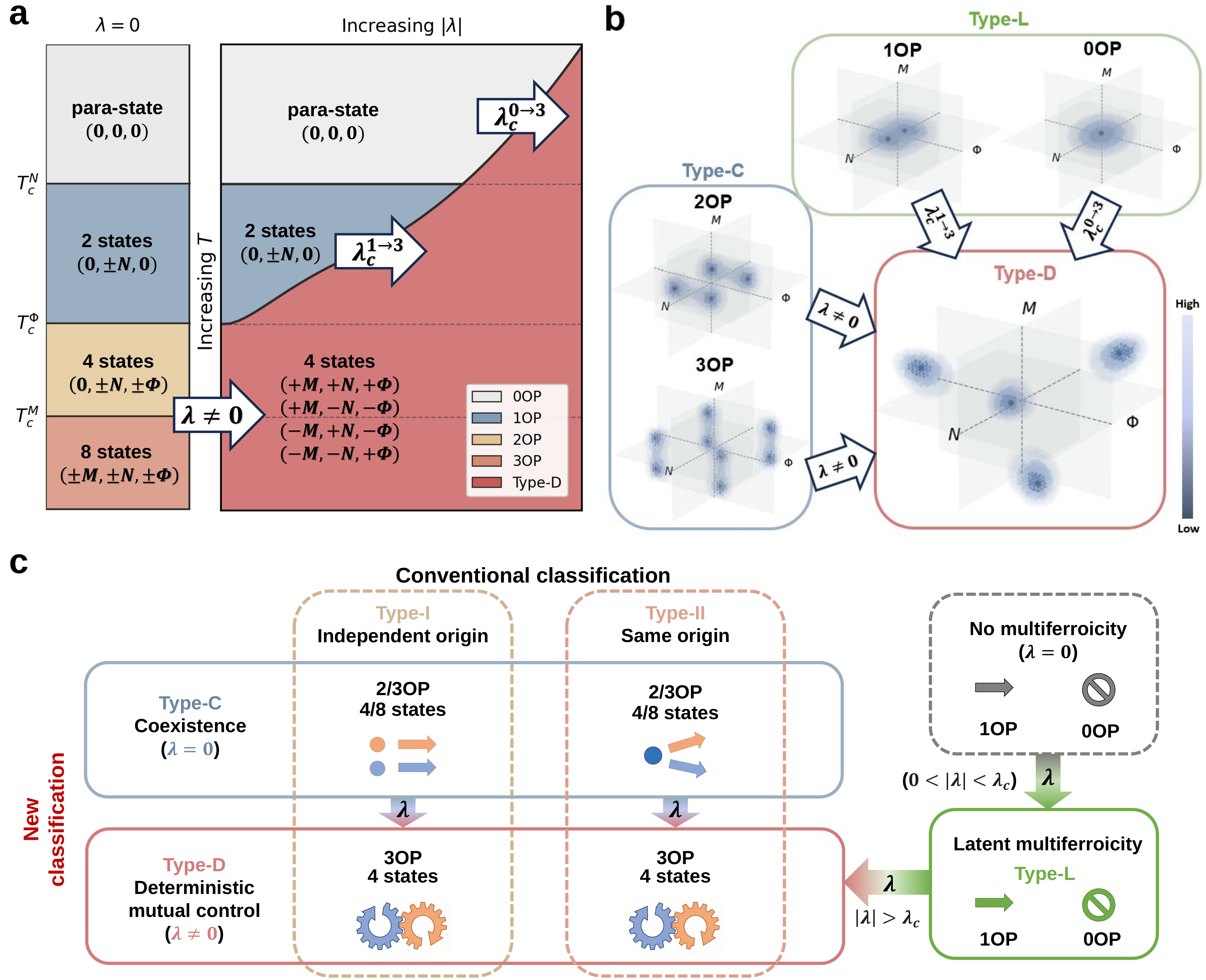}
\caption{Thermodynamics and reclassification of trilinear multiferroics.
\textbf{a}, $T$-$\lambda$ phase diagram and \textbf{b}, corresponding Landau free energy landscapes. Non-zero $\lambda$ can break the energy degeneracies of various $\lambda=0$ parent phases, universally driving them into the Type-D phase.
\textbf{c}, Proposed reclassification scheme. Moving beyond origin-based definitions, we categorize multiferroics into Type-C (coexistence), Type-D (deterministic switching), and Type-L (latent).
}
\label{thermalstate}
 \end{figure*}

With the trilinear vertex established, we first examine the thermodynamic phase diagram in the simplest scenario with $\lambda = 0$.
In this case, the zero-field ground-state energy degeneracy depends solely on the number of condensed OPs rather than their ordering sequence.
We therefore select a representative critical-temperature hierarchy $T_c^N > T_c^\Phi > T_c^M$. As illustrated in Fig.~\ref{thermalstate}a (left), lowering the temperature drives the system sequentially from the para-phase (0OP) through singly-ordered AFM (1OP) and doubly-ordered (2OP) phases into the triply-ordered (3OP) phase.
The corresponding free-energy landscapes host one $(0,0,0)$, two $(0,\pm N,0)$, four $(0,\pm N,\pm\Phi)$, and eight $(\pm M,\pm N,\pm\Phi)$ degenerate minima (Fig.~\ref{thermalstate}b).
Notably, for all possible phases with $\lambda=0$, the Landau free energy remains invariant under the sign reversal of any order, leading to mere coexistence without sign-locking, which we categorize as Type-C phases.

However, activating the trilinear coupling ($\lambda \neq 0$) fundamentally reshapes this thermodynamic landscape, driving spontaneous phase transitions into a sign-locked regime that we define as Type-D (deterministic control; arrows in Fig.~\ref{thermalstate}a).
Taking the low-temperature 3OP phase as a starting point, $\lambda MN\Phi$ lifts the eight-fold energy degeneracy by selectively stabilizing four ground states (Fig.~\ref{thermalstate}b, bottom-right), such that fixing one OP deterministically locks the relative orientation of the other two.
In the 2OP phase, any non-zero $\lambda$ spontaneously induces the third OP to lower the total energy through $\lambda MN \Phi$, thus instantly transforming the system into the Type-D phase.
Remarkably, a sufficiently strong $\lambda$ can also induce robust multiferroicity even in systems intrinsically possessing only 1 or 0 orders. For example, for the 1OP phase, we consider an AFM state with $\alpha_N < 0$, $\alpha_M > 0$ and $\alpha_\Phi > 0$. At $\lambda = 0$, the system minimizes at $M=\Phi=0$ with $N_0 = \pm \sqrt{-\alpha_N / 2\beta_N}$. Introducing $\lambda \neq 0$ couples to $M$ and $\Phi$ and changes the Landau free energy landscape. The local thermodynamic stability of the original AFM state requires the Hessian matrix of Eq.~\ref{Landau} to be strictly positive definite (see SI, Sect.~V), establishing a threshold
\begin{equation}
    \lambda_c^{1\to3} = \sqrt{4\alpha_M \alpha_\Phi / N_0^2}
\label{threshold}
\end{equation}
Once $|\lambda|>\lambda_c^{1\to3}$, the 1OP minimum loses local stability, and the system can spontaneously transform into a Type-D phase.
Moreover, this paradigm extends even to the 0OP phase. Through a similar mechanism, exceeding a threshold $\lambda_c^{0\rightarrow3}$ can also drive a high-temperature para-phase into a Type-D phase (see SI, Sect.~V).

The $\lambda$-driven phase transitions motivate us to propose a reclassification of multiferroics based on control capacity rather than microscopic origin.
As shown in Fig.~\ref{thermalstate}c, the conventional origin-based framework focuses on how ferroic orders emerge, distinguishing independent-origin (Type-I) from shared-origin driven (Type-II) systems
~\cite{hur2004electric,katsura2005spin,weng2016inversion,tokunaga2010multiferroic,xu2024firstprinciples}.
However, even-power couplings alone cannot guarantee ferroic sign-locking, rendering
some Type-II systems phenomenologically manifest as mere order coexistence similar to Type-I; we thus collectively categorize them as Type-C.
By contrast, non-zero $\lambda$ leads to sign-locking between ferroic orders regardless of independent or shared origin, reclassifying even canonical Type-I systems
into the Type-D regime.
This new classification carries profound practical implications: whereas Type-II multiferroics are typically restricted to low operating temperatures, our trilinear framework enables high-temperature Type-D engineering by coupling robust, independent ferroic orders with high intrinsic transition temperatures.

\begin{figure*}[hptb]
\centering
\includegraphics[width=15cm]{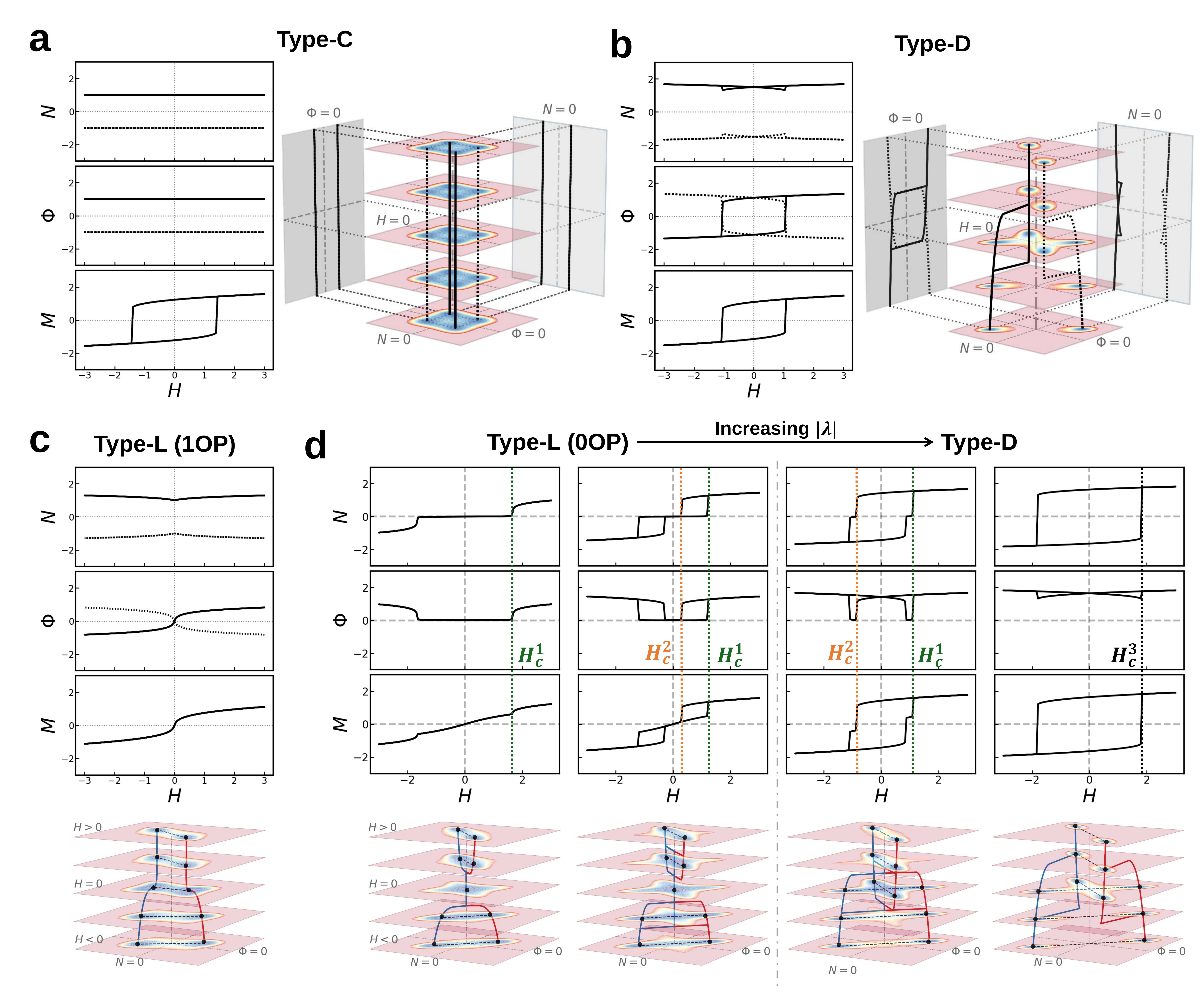}
\caption{Magnetic field responses in Type-C/D/L multiferroics. \textbf{a}, Non-coupled magnetic field response (left) and phase trajectories (right) in Type-C phase with $\lambda=0$. \textbf{b}, Fully coupled hysteresis in Type-D systems, preferentially reversing $\Phi$.
\textbf{c}, Field response in 1OP (AFM) Type-L regime where $0<|\lambda|<\lambda_{c}^{1\rightarrow3}$ (upper panel).
\textbf{d}, Evolution of field responses from a 0OP-based Type-L regime to Type-D phase driven by increasing $\lambda$ (upper panel). Corresponding 3D Landau free energy landscapes mapping the thermodynamic evolution are displayed in the lower panel.
}
\label{response1}
\end{figure*}

\subsection*{Field Responses in Trilinear Multiferroics}

Beyond guiding material design, our new classification further dictates nontrivial dynamic responses to external fields, revealing previously unexplored physical regimes.
To elucidate the dynamic mechanisms, we map the experimentally measurable hysteresis curves directly to the trajectories of the Landau free energy minima within the three-dimensional (3D) OP space.
We first examine the contrasting behaviors of Type-C and Type-D phases under a magnetic field $H$.
For the Type-C phase where $\lambda=0$, the applied $H$ solely modulates $M$, leaving $N$ and $\Phi$ unperturbed. The trajectories of the Landau free energy minima are straight vertical lines, reflecting the complete inability for mutual control (Fig.~\ref{response1}a).
By contrast, in the Type-D phase, the system spontaneously possesses all three OPs at zero-field. The robust trilinear invariant rigidly locks their relative signs, yielding fully coupled hysteresis loops (Fig.~\ref{response1}b).
Notably, when $H$ reverses $M$, the system must deterministically flip either $N$ or $\Phi$ to minimize the Landau free energy, and the specific switching pathway is determined by relative intrinsic energy barriers.

Remarkably, in non-multiferroic phases with non-zero $\lambda$ (Fig.~\ref{thermalstate}a, right, blue and gray region), although a weak $\lambda$ alone may not suffice to drive a spontaneous Type-D state, its effect can always be amplified by an external field such as $H$, leading to a field-activated deterministic control.
We define this unique sub-critical regime as the latent multiferroics (Type-L), which is qualitatively different from the conventional trivial non-multiferroic phase where $\lambda=0$ (Fig.~\ref{thermalstate}c, green box).
In this Type-L regime, when external field induces a finite conjugate order, the weak trilinear energy gain can also be enhanced, leading to a field-activated Type-D multiferroic state.
We demonstrate this mechanism across two representative non-multiferroic parent phases.
In a 1OP AFM parent phase with $0<|\lambda|<\lambda_{c}^{1\rightarrow3}$, where $N$ is already condensed, sweeping $H$ induces $M$, which continuously forces the emergence of $\Phi$ to minimize the free energy. This smoothly achieves robust, field-induced deterministic mutual control without opening a hysteresis loop (Fig.~\ref{response1}c).
In a high-temperature 0OP para-phase ($0 < |\lambda| < \lambda_c^{0\rightarrow 3}$), $H$ must overcome the energy penalties of two uncondensed orders ($N$ and $\Phi$), producing a sharp threshold behavior (Fig.~\ref{response1}d).
$N$ and $\Phi$ remain zero until $H$ exceeds a critical field $H_c^1$ (first column). As $|\lambda|$ increases, the field-induced minima become metastable with distinct forward ($H_c^1$) and backward ($H_c^2$) switching fields, generating a double hysteresis loop that phenomenologically resembles antiferroelectric switching yet stems from a purely trilinear mechanism (second column).
Exceeding $\lambda_c^{0\rightarrow 3}$ drives the system into the Type-D phase, where further increasing $|\lambda|$ destabilizes the trapped para-state and merges the multi-step loops into a single coupled hysteresis loop (third and fourth columns).
Crucially, the unexplored Type-L regime reveals a more general design principle: any AFM system could become a Type-D multiferroic system as long as a finite net total magnetization is introduced, either spontaneously or extrinsically.

\begin{figure*}[hptb]
\centering
\includegraphics[width=15cm]{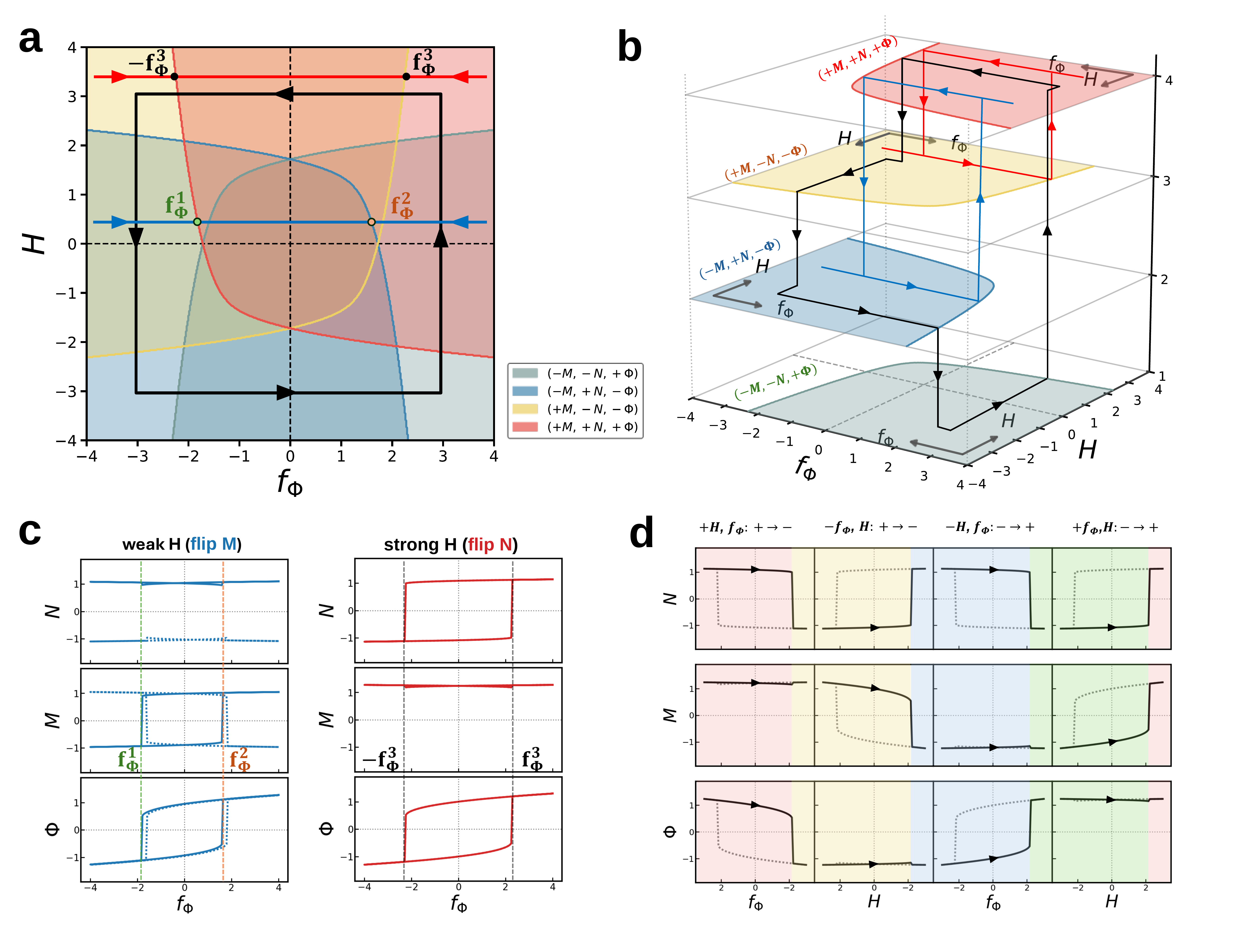}
\caption{Multi-field responses and four-state switching in Type-D phases. \textbf{a}, Multi-state phase diagram and \textbf{b}, corresponding 3D state space mapping the instability boundaries and dynamic switching pathways among four ground states. \textbf{c}, Bias-selective switching: a weak $H$ bias (left) flips $M$ and $\Phi$, whereas a strong $H$ bias (right) rigidly clamps $M$ to deterministically reverse $N$. \textbf{d}, Closed four-state memory cycle driven by an orthogonal ($f_\Phi$, $H$) sweeping protocol (black loop in \textbf{a, b}).
}
\label{response2}
\end{figure*}

More importantly, practical spintronics demand two key capabilities: deterministic control between $M$ and $P/\varepsilon$, and actively manipulating the inert AFM order $N$. To demonstrate these capabilities within our trilinear framework, we investigate the macroscopic dynamic responses under the combined modulation of $H$ and $f_\Phi$ in Type-D systems.
We first map a multi-state phase diagram (Fig.~\ref{response2}a) by simulating experimental unidirectional field-sweeping measurements. Starting from each of the four ground states, we independently scan both $H$ and $f_\Phi$ to determine their respective instability boundaries.
Once the system transitions into a new stable state, its subsequent response is strictly governed by the corresponding boundary, suggesting that hysteresis can be described as a dynamic process of switching among the four individual ground states (Fig.~\ref{response2}b).
Consequently, such path dependence can be rationally designed to control desired orders.
For example, assuming $N$ possesses a higher switching barrier, sweeping $f_\Phi$ under a fixed $H$ bias reverses $\Phi$ and then deterministically alters $M$.
This drives transitions between $(+M,+N,+\Phi)$ and $(-M,+N,-\Phi)$ (red and blue manifolds in Fig.~\ref{response2}b) at asymmetric coercive fields $f_\Phi^1$ and $f_\Phi^2$, producing a bias-shifted hysteresis loop (Fig.~\ref{response2}c, left).
Conversely, applying a strong static $H$ bias rigidly clamps $M$; sweeping $f_\Phi$ is then forced to overcome the $N$ reversal barrier and deterministically control $N$ alongside $\Phi$.
The system then switches exclusively between the red $(+M,+N,+\Phi)$ and yellow $(+M,-N,-\Phi)$ states at symmetric coercive fields ($\pm f_\Phi^3$), successfully realizing the direct electrical control of the AFM order (Fig.~\ref{response2}c, right).

Exploiting this path dependence, we design a closed cycle to sequentially traverse all four degenerate ground states (black trajectory in Fig.~\ref{response2}a,b).
As illustrated in Fig.~\ref{response2}d, an orthogonal field-sweeping protocol, which sequentially alternates the sweeps of $H$ and $f_\Phi$ while holding the complementary field constant, drives the system step-by-step through each ground state.
This protocol shows how a sequence of electric (or stress) and magnetic field pulses of suitable amplitudes can deterministically write, store, and switch among these four logic states.
Beyond conventional binary storage, our trilinear framework establishes an operational blueprint for designing multi-state non-volatile memories and advanced logic gates with AFM architectures.

\subsection*{Material Realization of Trilinear Multiferroics}

\begin{figure*}[tb]
\centering
\includegraphics[width=15cm]{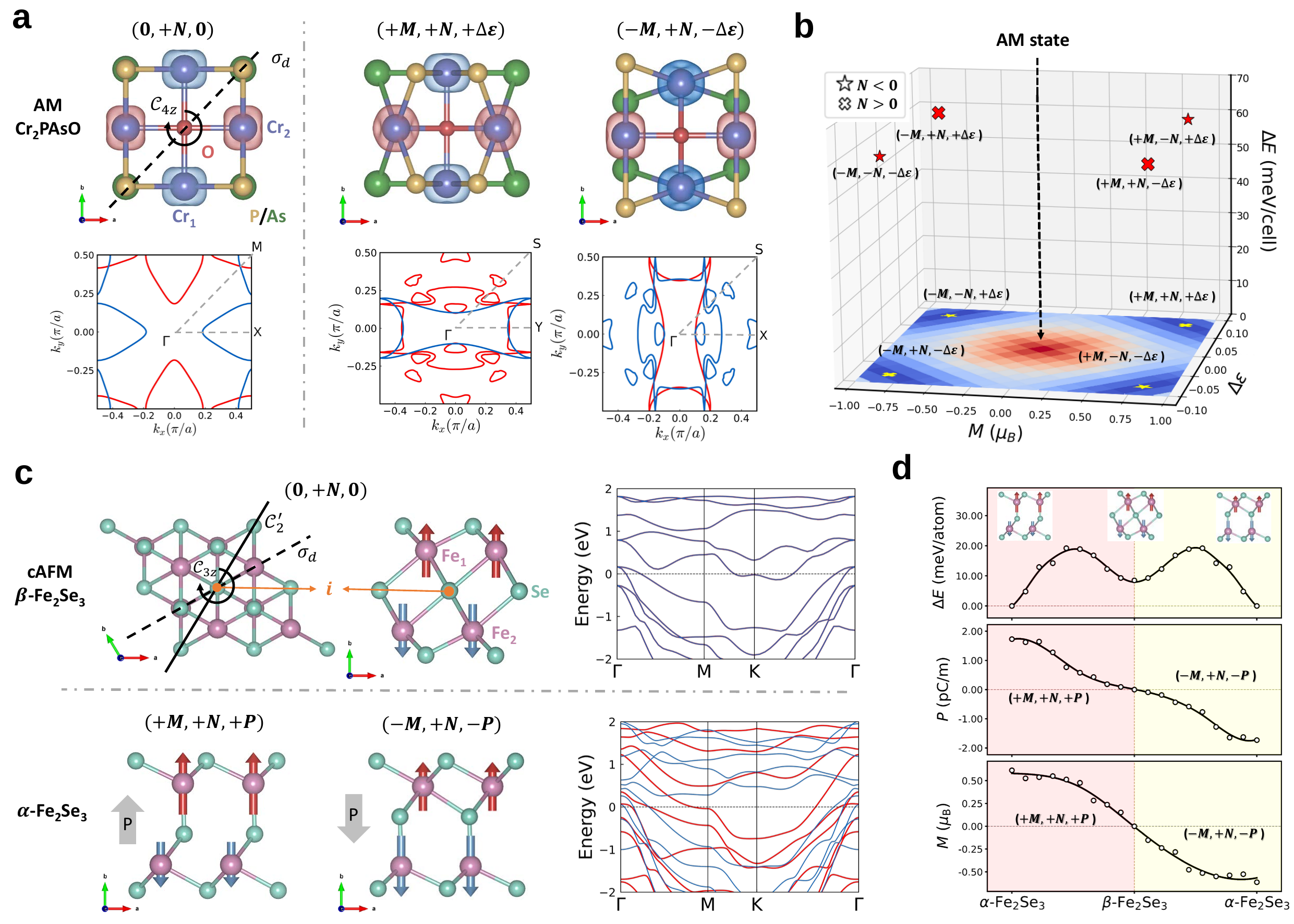}
\caption{Material realization of Type-D multiferroics in 2D AFMs. \textbf{a}, Crystal structures and spin-split Fermi surfaces (red/blue denote opposite spins) of the parent AM phase and the ground states in Cr$_2$PAsO. \textbf{b}, First-principles 3D energy landscape of Cr$_2$PAsO, confirming the quadruple-well topology with four strictly sign-locked ground states.
\textbf{c}, Crystal structures and the corresponding band structures in Fe$_2$Se$_3$. \textbf{d}, Evolution of energy, electric polarization $P$, and net magnetization $M$ along the NEB pathway in Fe$_2$Se$_3$, demonstrating magnetoelectric sign-locking and cross-control.
}
\label{material}
 \end{figure*}

To bridge our theoretical framework with real materials, we explore the rational design of Type-D multiferroics (Extended Data Fig.~\ref{ed:design}).
Building on the two representative multiferroic channels established in Fig.~\ref{illustration}a (right), we realize intrinsic 2D Type-D multiferroics through targeted chemical design of the V$_2$Se$_2$O and In$_2$Se$_3$ prototypes.
Whereas pristine V$_2$Se$_2$O remains paraelastic and In$_2$Se$_3$ is nonmagnetic, chemical tailoring can simultaneously trigger AFM and real-space ferroic instabilities~\cite{Duan21p2316,xu2026chemical}, driving spontaneous multiferroic phase transitions (SI, Sect.~III).
Along the magnetoelastic pathway, we design Janus monolayer Cr$_2$PAsO on the V$_2$Se$_2$O lattice (Fig.~\ref{material}a).
Unlike pristine V$_2$Se$_2$O ($D_{4h}$, MPG $4'/mm'm$), out-of-plane P/As asymmetry in Cr$_2$PAsO lowers the crystallographic symmetry to $C_{4v}$, realizing the compensated parent AM phase $4'm'm$ (SI, Table~SI, No.~46) while preserving the identical $M_z N_z \Delta\varepsilon$ trilinear invariant (SI, Eq.~70).
In this parent AM phase, opposite Cr spin sublattices are strictly compensated by $\mathcal{C}_{4z}$ and diagonal mirror $\sigma_d$ crystal pairing symmetries (alongside $\mathcal{C}_{2z}$ and $\sigma_v\mathcal{T}$), yielding a four-fold symmetric spin-split Fermi surface with $M = 0$.
First-principles calculations reveal soft-mode phonon instabilities that drive a spontaneous ferroelastic distortion ($\mathcal{C}_{4z} \to \mathcal{C}_{2z}$, reducing the MPG to $m'm'2$) with a finite normal strain $\Delta\varepsilon \neq 0$ and a switching energy barrier of $\sim 68~\mathrm{meV/atom}$ (SI, Sect.~VI).
Breaking $\mathcal{C}_{4z}$ and $\sigma_d$ lifts the exact spin compensation, generating a robust net magnetization ($M \approx \pm 0.86~\mu_{\mathrm{B}}/\mathrm{cell}$) and spin-polarized Fermi surfaces.
The calculated potential energy surface (Fig.~\ref{material}b) exhibits a quadruple-well topology in exact agreement with our Landau model: the parent AM phase sits at a central energy maximum surrounded by four degenerate sign-locked ground states (yellow markers), while the four sign-mismatched states (red markers) lie $\sim 58$~meV/cell higher in energy. This mechanism readily extends to other strain channels, such as shear-strain-driven ($\varepsilon_{xy}$) $M_zN_z\varepsilon_{xy}$ coupling in monolayer AM TeZr$_2$ (Extended Data Fig.~\ref{ed:te}).

To realize the magnetoelectric $M N P$ coupling, we substitute magnetic cations into the In$_2$Se$_3$ lattice~\cite{Ding17p14956,Zhou17p5508,Duan21p2316}, identifying monolayer Fe$_2$Se$_3$ as a prime candidate (Fig.~\ref{material}c).
In the centrosymmetric $\beta$-phase lattice ($D_{3d}$), 
spatial inversion $\mathcal{P}$ exchanges the two opposite-spin Fe sublattices, yielding a $\mathcal{PT}$-symmetric AFM state (MPG $\bar3'm'$) with spin-degenerate bands.
A spontaneous polar distortion into the $\alpha$-Fe$_2$Se$_3$ phase ($C_{3v}$, MPG $3m'$) breaks $\mathcal{P}$, inducing an out-of-plane polarization ($P \approx 1.73$~pC/m) and rendering the two Fe sites inequivalent.
This lifts spin compensation to generate unequal local moments, a net magnetization ($M \approx \pm 0.58\,\mu_{\mathrm{B}}/\mathrm{cell}$), and spin-split bands.
The calculated band structure identifies $\alpha$-Fe$_2$Se$_3$ as a polar metal with a net ferrimagnetic moment.
In such a 2D ``ferroelectric metal"~\cite{kolodiazhnyi2010persistence,filippetti2016prediction}, the out-of-plane polarization can be determined directly by the spatial asymmetry of the charge distribution (the electric dipole moment).
Previous studies also confirm that ferroelectricity can coexist with metallicity~\cite{Kim16p68,lu2019ferroelectricity}, and out-of-plane polarization in metallic WTe$_2$ can be robustly switched using external gate electrodes~\cite{Fei18p336}.
Therefore, 2D Fe$_2$Se$_3$ serves as a genuine platform for trilinear multiferroicity even without SOC.

We further investigate the deterministic switching of magnetism in Fe$_2$Se$_3$ through polarization reversal. Our nudged elastic band (NEB) calculations reveal a polar-to-nonpolar structural pathway with a modest energy barrier of $\sim$19 meV/atom, as shown in Fig.~\ref{material}d. Along this pathway, the out-of-plane polarization $P$ and net magnetization $M$ evolve in a correlated manner, demonstrating the ferroic sign-locking predicted by the trilinear coupling. Importantly, this mechanism is compatible with collinear order in the presence of SOC. The $D_{3d}$ parent permits $\lambda_\perp P_z(M_xN_x+M_yN_y)+\lambda_z P_zM_zN_z$, with $\lambda_\perp=\lambda_z$ in the exchange-only limit (SI, Sects.~II.H and III.B).
For the out-of-plane collinear configuration, the coupling reduces to $\lambda_zP_zM_zN_z=\lambda_zP_z(\boldsymbol{M}_1^2-\boldsymbol{M}_2^2)$, revealing that polarization can induce net magnetization through unequal sublattice magnetic moments without requiring spin canting, distinguishing our symmetry-guided approach from conventional canting-driven multiferroicity.

\subsection*{Outlook and Conclusion}

A compelling advantage of our symmetry-guided framework lies in its universality across diverse magnetic configurations and crystal symmetries, where AFM order broadly encompasses all compensated long-range magnetic states—both collinear and non-collinear—with vanishing net magnetization. Crucially, although SOC-driven magnetic canting offers a familiar realization, explicit SOC is not required: non-zero net polarization (or strain) and magnetization can emerge purely non-relativistically, for instance via spontaneous Fermi-surface instabilities. Beyond this non-relativistic collinear limit, our paradigm naturally encompasses relativistic and non-collinear regimes.
For example, the Dzyaloshinskii-Moriya interaction (DMI), historically treated as a SOC-driven canting perturbation~\cite{dzyaloshinsky1958thermodynamic,moriya1960anisotropic,Fennie2008PhysRevLett.100.167203}, can be reformulated within our framework as an antisymmetric trilinear invariant, $(M_x N_y - M_y N_x)P_z$ (see Extended Data Fig.~\ref{ed:mof}).
Likewise, conventional piezomagnetism~\cite{ma2021multifunctional} and linear magnetoelectricity~\cite{fiebig2005revival} emerge as the perturbative Type-L limit of our theory, whereas hybrid improper ferroelectricity~\cite{bousquet2008improper,benedek2011hybrid} represents its structural counterpart. Treating $\boldsymbol{M}$, $\boldsymbol{N}$, and $\boldsymbol{\Phi}$ on an equal thermodynamic footing further unlocks spontaneous Type-D condensation and deterministic four-state switching.
For more complex non-collinear spin textures, such as spin spirals or kagome magnets, the framework remains equally robust by replacing the collinear N\'eel vector $\boldsymbol{N}$ with symmetry-adapted magnetic multipoles that transform under the relevant crystal pairing symmetries. Moreover, while our analysis has centered on $\mathcal{R/M/P}$-paired AFMs, the trilinear mechanism predicted for $\mathcal{\tau}$-paired AFMs is corroborated by recent studies linking $\boldsymbol{\tau}$-breaking AFM orders to periodic lattice distortions, as manifested in fractional quantum ferroelectricity~\cite{Dong2026Fractional} and coplanar dual-sublattice altermagnets~\cite{dai2026switchablealtermagnetismspininducedimproper}.
On a technological level, the strict sign-locking in the Type-D phase enables fully electrical operations, leveraging spin-orbit torque (SOT) on the induced $M$ for efficient writing and the anomalous Hall effect (AHE) for non-destructive reading.
This trilinear multiferroicity perfectly unites the robust stability of the AFM order with the operational accessibility of ferromagnets, laying a practical foundation for non-volatile multi-state memories.

In conclusion, we establish the AFM order as a crucial mediator that unlocks deterministic mutual control by bypassing fundamental symmetry limits through trilinear couplings. This mechanism provides a new physical picture that shifts the research paradigm from microscopic origin to actual control capacity, classifying multiferroics into Type-C, Type-D, and Type-L. Within this framework, we uncover nontrivial field responses in the Type-L regime, demonstrating that external fields can activate deterministic cross-control even directly from high-temperature, non-multiferroic parent phases. By freeing multiferroic design from the need for complex spin textures, this symmetry-guided paradigm unlocks the functional potential of antiferromagnets, providing a universal theoretical blueprint to engineer versatile and robust platforms for next-generation spintronic devices.

\newpage
\subsection*{Acknowledgments}
This work is supported by the Hong Kong Research Grants Council (CRS\_HKUST603/25, C6046-24G, 16304523, 16311125, 16311226, and AoE\_P-604\_25-R).
S.-W. C. acknowledges the support from the Yushan Scholar Program under the Ministry of Education of Taiwan.
W. D. acknowledges the support from the
Basic Science Center Project of NSFC (Grant No. 52388201), the  Quantum Science and Technology-National Science and Technology Major Project (Grant No. 2023ZD0300500), the Fundamental and Interdisciplinary Disciplines Breakthrough Plan of the Ministry of Education of China (Grant No. JYB2025XDXM408).

\newpage
{\bf{References}}
\bibliographystyle{naturemag}
\bibliography{JH}

@article{phonopy-phono3py-JPSJ,
  author  = {Togo, Atsushi},
  title   = {First-principles Phonon Calculations with Phonopy and Phono3py},
  journal = {J. Phys. Soc. Jpn.},
  volume  = {92},
  number  = {1},
  pages   = {012001},
  year    = {2023},
  doi     = {10.7566/JPSJ.92.012001}
}

@article{He2010Cr2O3,
  author  = {He, Xi and Wang, Yi and Wu, Ning and Caruso, Anthony N. and Vescovo, Elio and Belashchenko, Kirill D. and Dowben, Peter A. and Binek, Christian},
  title   = {Robust isothermal electric control of exchange bias at room temperature},
  journal = {Nat. Mater.},
  volume  = {9},
  number  = {7},
  pages   = {579--585},
  year    = {2010},
  doi     = {10.1038/nmat2785}
}

@article{Chu2020MnPS3,
  author  = {Chu, Hao and Roh, Chang Jae and Island, Joshua O. and Li, Chen and Lee, Sungmin and Chen, Jingjing and Park, Je-Geun and Young, Andrea F. and Lee, Jong Seok and Hsieh, David},
  title   = {Linear magnetoelectric phase in ultrathin {MnPS}$_{3}$ probed by optical second harmonic generation},
  journal = {Phys. Rev. Lett.},
  volume  = {124},
  number  = {2},
  pages   = {027601},
  year    = {2020},
  doi     = {10.1103/PhysRevLett.124.027601}
}

@article{Fennie2008PhysRevLett.100.167203,
  title = {Ferroelectrically Induced Weak Ferromagnetism by Design},
  author = {Fennie, Craig J.},
  journal = {Phys. Rev. Lett.},
  volume = {100},
  issue = {16},
  pages = {167203},
  numpages = {4},
  year = {2008},
  month = {Apr},
  publisher = {American Physical Society},
  doi = {10.1103/PhysRevLett.100.167203},
}

@article{xu2024firstprinciples,
  author  = {Xu, Changsong and Yu, Hongyu and
             Wang, Junling and Xiang, Hongjun},
  title   = {First-Principles Approaches to
             Magnetoelectric Multiferroics},
  journal = {Annu. Rev. Condens. Matter Phys.},
  volume  = {15},
  pages   = {85--108},
  year    = {2024},
  doi     = {10.1146/annurev-conmatphys-032922-102353}
}

@book{neumann1885vorlesungen,
  author = {Neumann, Franz Ernst},
  editor = {Meyer, Oskar Emil},
  title = {Vorlesungen {\"u}ber die Theorie der Elasticit{\"a}t der festen K{\"o}rper und des Licht{\"a}thers},
  publisher = {B. G. Teubner},
  address = {Leipzig},
  year = {1885}
}

@article{spaldin2005renaissance,
  author = {Spaldin, Nicola A. and Fiebig, Manfred},
  title = {The renaissance of magnetoelectric multiferroics},
  journal = {Science},
  volume = {309},
  number = {5733},
  pages = {391--392},
  year = {2005},
  doi = {10.1126/science.1113357}
}

@article{fiebig2005revival,
  author = {Fiebig, Manfred},
  title = {Revival of the magnetoelectric effect},
  journal = {J. Phys. D: Appl. Phys.},
  volume = {38},
  number = {8},
  pages = {R123--R152},
  year = {2005},
  doi = {10.1088/0022-3727/38/8/R01}
}

@article{eerenstein2006multiferroic,
  author = {Eerenstein, W. and Mathur, N. D. and Scott, J. F.},
  title = {Multiferroic and magnetoelectric materials},
  journal = {Nature},
  volume = {442},
  pages = {759--765},
  year = {2006},
  doi = {10.1038/nature05023}
}

@article{cheong2007twist,
  author = {Cheong, Sang-Wook and Mostovoy, Maxim},
  title = {Multiferroics: a magnetic twist for ferroelectricity},
  journal = {Nat. Mater.},
  volume = {6},
  pages = {13--20},
  year = {2007},
  doi = {10.1038/nmat1804}
}

@article{khomskii2009classifying,
  author = {Khomskii, Daniel},
  title = {Classifying multiferroics: Mechanisms and effects},
  journal = {Physics},
  volume = {2},
  pages = {20},
  year = {2009},
  doi = {10.1103/Physics.2.20}
}

@article{tokura2014spinorigin,
  author = {Tokura, Yoshinori and Seki, Shinichiro and Nagaosa, Naoto},
  title = {Multiferroics of spin origin},
  journal = {Rep. Prog. Phys.},
  volume = {77},
  number = {7},
  pages = {076501},
  year = {2014},
  doi = {10.1088/0034-4885/77/7/076501}
}

@article{fiebig2016evolution,
  author = {Fiebig, Manfred and Lottermoser, Thomas and Meier, Dennis and Trassin, Morgan},
  title = {The evolution of multiferroics},
  journal = {Nat. Rev. Mater.},
  volume = {1},
  pages = {16046},
  year = {2016},
  doi = {10.1038/natrevmats.2016.46}
}

@article{spaldin2019advances,
  author = {Spaldin, Nicola A. and Ramesh, R.},
  title = {Advances in magnetoelectric multiferroics},
  journal = {Nat. Mater.},
  volume = {18},
  pages = {203--212},
  year = {2019},
  doi = {10.1038/s41563-018-0275-2}
}

@article{lottermoser2004magnetic,
  author = {Lottermoser, Thomas and Lonkai, Thomas and Amann, Uwe and Hohlwein, Dietmar and Ihringer, J{\"o}rg and Fiebig, Manfred},
  title = {Magnetic phase control by an electric field},
  journal = {Nature},
  volume = {430},
  pages = {541--544},
  year = {2004},
  doi = {10.1038/nature02728}
}

@article{heron2014deterministic,
  author = {Heron, J. T. and Bosse, J. L. and He, Q. and Gao, Y. and Trassin, M. and Ye, L. and Clarkson, J. D. and Wang, C. and Liu, Jian and Salahuddin, S. and Ralph, D. C. and Schlom, D. G. and {\'{I}}{\~n}iguez, J. and Huey, B. D. and Ramesh, R.},
  title = {Deterministic switching of ferromagnetism at room temperature using an electric field},
  journal = {Nature},
  volume = {516},
  pages = {370--373},
  year = {2014},
  doi = {10.1038/nature14004}
}

@article{dong2015multiferroic,
  author = {Dong, Shuai and Liu, Jun-Ming and Cheong, Sang-Wook and Ren, Zhifeng},
  title = {Multiferroic materials and magnetoelectric physics: symmetry, entanglement, excitation, and topology},
  journal = {Adv. Phys.},
  volume = {64},
  number = {5--6},
  pages = {519--626},
  year = {2015},
  doi = {10.1080/00018732.2015.1114338}
}

@article{dong2019magnetoelectricity,
  author = {Dong, Shuai and Xiang, Hongjun and Dagotto, Elbio},
  title = {Magnetoelectricity in multiferroics: a theoretical perspective},
  journal = {Natl. Sci. Rev.},
  volume = {6},
  number = {4},
  pages = {629--641},
  year = {2019},
  doi = {10.1093/nsr/nwz023}
}

@article{xiang2013unified,
  author = {Xiang, H. J. and Wang, P. S. and Whangbo, M.-H. and Gong, X. G.},
  title = {Unified model of ferroelectricity induced by spin order},
  journal = {Phys. Rev. B},
  volume = {88},
  pages = {054404},
  year = {2013},
  doi = {10.1103/PhysRevB.88.054404}
}

@article{anderson1963plasmons,
  author = {Anderson, P. W.},
  title = {Plasmons, Gauge Invariance, and Mass},
  journal = {Phys. Rev.},
  volume = {130},
  number = {1},
  pages = {439--442},
  year = {1963},
  doi = {10.1103/PhysRev.130.439}
}

@article{englert1964broken,
  author = {Englert, F. and Brout, R.},
  title = {Broken Symmetry and the Mass of Gauge Vector Mesons},
  journal = {Phys. Rev. Lett.},
  volume = {13},
  pages = {321--323},
  year = {1964},
  doi = {10.1103/PhysRevLett.13.321}
}

@article{higgs1964broken,
  author = {Higgs, Peter W.},
  title = {Broken Symmetries and the Masses of Gauge Bosons},
  journal = {Phys. Rev. Lett.},
  volume = {13},
  pages = {508--509},
  year = {1964},
  doi = {10.1103/PhysRevLett.13.508}
}

@article{weinberg1967leptons,
  author = {Weinberg, Steven},
  title = {A Model of Leptons},
  journal = {Phys. Rev. Lett.},
  volume = {19},
  pages = {1264--1266},
  year = {1967},
  doi = {10.1103/PhysRevLett.19.1264}
}

@article{bousquet2008improper,
  author = {Bousquet, Eric and Dawber, Matthew and Stucki, Nicolas and Lichtensteiger, C{\'e}line and Hermet, Patrick and Gariglio, Stefano and Triscone, Jean-Marc and Ghosez, Philippe},
  title = {Improper ferroelectricity in perovskite oxide artificial superlattices},
  journal = {Nature},
  volume = {452},
  pages = {732--736},
  year = {2008},
  doi = {10.1038/nature06817}
}

@article{benedek2011hybrid,
  author = {Benedek, Nicole A. and Fennie, Craig J.},
  title = {Hybrid Improper Ferroelectricity: A Mechanism for Controllable Polarization-Magnetization Coupling},
  journal = {Phys. Rev. Lett.},
  volume = {106},
  pages = {107204},
  year = {2011},
  doi = {10.1103/PhysRevLett.106.107204}
}

@article{smejkal2022beyond,
  author = {{\v{S}}mejkal, Libor and Sinova, Jairo and Jungwirth, Tomas},
  title = {Beyond Conventional Ferromagnetism and Antiferromagnetism: A Phase with Nonrelativistic Spin and Crystal Rotation Symmetry},
  journal = {Phys. Rev. X},
  volume = {12},
  pages = {031042},
  year = {2022},
  doi = {10.1103/PhysRevX.12.031042}
}

@article{smejkal2022landscape,
  author = {{\v{S}}mejkal, Libor and Sinova, Jairo and Jungwirth, Tomas},
  title = {Emerging Research Landscape of Altermagnetism},
  journal = {Phys. Rev. X},
  volume = {12},
  pages = {040501},
  year = {2022},
  doi = {10.1103/PhysRevX.12.040501}
}

@article{liu2022spingroup,
  author = {Liu, Pu and Li, Jingwei and Han, Junsheng and Wan, Xiangang and Liu, Qihang},
  title = {Spin-Group Symmetry in Magnetic Materials with Negligible Spin-Orbit Coupling},
  journal = {Phys. Rev. X},
  volume = {12},
  pages = {021016},
  year = {2022},
  doi = {10.1103/PhysRevX.12.021016}
}

@article{song2025altermagnets,
  author = {Song, Cheng and Bai, Hua and Zhou, Zhiyuan and Han, Lei and Reichlova, Helena and Dil, J. Hugo and Liu, Junwei and Chen, Xianzhe and Pan, Feng},
  title = {Altermagnets as a new class of functional materials},
  journal = {Nat. Rev. Mater.},
  volume = {10},
  pages = {473--485},
  year = {2025},
  doi = {10.1038/s41578-025-00779-1}
}

@article{ma2021multifunctional,
  author = {Ma, Hai-Yang and Hu, Mengli and Li, Nana and Liu, Jianpeng and Yao, Wang and Jia, Jin-Feng and Liu, Junwei},
  title = {Multifunctional antiferromagnetic materials with giant piezomagnetism and noncollinear spin current},
  journal = {Nat. Commun.},
  volume = {12},
  pages = {2846},
  year = {2021},
  doi = {10.1038/s41467-021-23127-7}
}

@article{hu2025catalog,
  author = {Hu, Mengli and Cheng, Xingkai and Huang, Zhenqiao and Liu, Junwei},
  title = {Catalog of {$C$}-Paired Spin-Momentum Locking in Antiferromagnetic Systems},
  journal = {Phys. Rev. X},
  volume = {15},
  pages = {021083},
  year = {2025},
  doi = {10.1103/PhysRevX.15.021083}
}

@article{han2024electrical,
  author = {Han, Lei and Fu, Xizhi and Peng, Rui and Cheng, Xingkai and Dai, Jiankun and Liu, Liangyang and Li, Yidian and Zhang, Yichi and Zhu, Wenxuan and Bai, Hua and Zhou, Yongjian and Liang, Shixuan and Chen, Chong and Wang, Qian and Chen, Xianzhe and Yang, Luyi and Zhang, Yang and Song, Cheng and Liu, Junwei and Pan, Feng},
  title = {Electrical 180-degree switching of {N{\'e}el} vector in spin-splitting antiferromagnet},
  journal = {Sci. Adv.},
  volume = {10},
  pages = {eadn0479},
  year = {2024},
  doi = {10.1126/sciadv.adn0479}
}

@article{zhou2025manipulation,
  author = {Zhou, Zhiyuan and Cheng, Xingkai and Hu, Mengli and Chu, Ruiyue and Bai, Hua and Han, Lei and Liu, Junwei and Pan, Feng and Song, Cheng},
  title = {Manipulation of the altermagnetic order in {CrSb} via crystal symmetry},
  journal = {Nature},
  volume = {638},
  pages = {645--650},
  year = {2025},
  doi = {10.1038/s41586-024-08436-3}
}

@article{lu2019ferroelectricity,
  title={Ferroelectricity with asymmetric hysteresis in metallic {LiOsO$_3$} ultrathin films},
  author={Lu, Jinlian and Chen, Gong and Luo, Wei and {\'I}{\~n}iguez, Jorge and Bellaiche, Laurent and Xiang, Hongjun},
  journal={Phys. Rev. Lett.},
  volume={122},
  number={22},
  pages={227601},
  year={2019},
  publisher={APS}
}

@article{filippetti2016prediction,
  title={Prediction of a native ferroelectric metal},
  author={Filippetti, Alessio and Fiorentini, Vincenzo and Ricci, Francesco and Delugas, Pietro and {\'I}{\~n}iguez, Jorge},
  journal={Nat. Comm.},
  volume={7},
  number={1},
  pages={11211},
  year={2016},
  publisher={Nature Publishing Group UK London}
}

@article{kolodiazhnyi2010persistence,
  title={Persistence of ferroelectricity in {BaTiO$_3$} through the insulator-metal transition},
  author={Kolodiazhnyi, T and Tachibana, M and Kawaji, H and Hwang, J and Takayama-Muromachi, E},
  journal={Phys. Rev. Lett.},
  volume={104},
  number={14},
  pages={147602},
  year={2010},
  publisher={APS}
}

@misc{dai2026switchablealtermagnetismspininducedimproper,
      title={Switchable Altermagnetism via Spin-Induced Improper Polarization}, 
      author={Zhihao Dai and Michele Reticcioli and Wei Ren and Hongjun Xiang and Alessandro Stroppa},
      year={2026},
      eprint={arxiv 2607.21930},
      archivePrefix={arXiv},
      primaryClass={cond-mat.mtrl-sci},
}

@article{mills1994quantum,
  title={Quantum and thermal effects in {$\mathrm{H}_2$} dissociative adsorption: Evaluation of free energy barriers in multidimensional quantum systems},
  author={Mills, Greg and J{\'o}nsson, Hannes},
  journal={Phys. Rev. Lett.},
  volume={72},
  number={7},
  pages={1124},
  year={1994},
  publisher={APS}
}

@article{momma2011vesta,
  title={{VESTA} 3 for three-dimensional visualization of crystal, volumetric and morphology data},
  author={Momma, Koichi and Izumi, Fujio},
  journal={J. Appl. Cryst.},
  volume={44},
  number={6},
  pages={1272--1276},
  year={2011},
  publisher={International Union of Crystallography}
}

@article{moriya1960anisotropic,
  title={Anisotropic superexchange interaction and weak ferromagnetism},
  author={Moriya, T{\^o}ru},
  journal={Phys. Rev.},
  volume={120},
  number={1},
  pages={91},
  year={1960},
  publisher={APS}
}

@article{dzyaloshinsky1958thermodynamic,
  title={A thermodynamic theory of “weak” ferromagnetism of antiferromagnetics},
  author={Dzyaloshinsky, Igor},
  journal={J. Phys. Chem. Solids.},
  volume={4},
  number={4},
  pages={241--255},
  year={1958},
  publisher={Elsevier}
}

@article{Dong2026Fractional,
  title = {Fractional Quantum Multiferroics from Coupling of Fractional Quantum Ferroelectricity and Altermagnetism},
  volume = {136},
  pages={136702},
  ISSN = {1079-7114},
  DOI = {10.1103/twhq-32db},
  number = {13},
  journal = {Phys. Rev. Lett.},
  publisher = {American Physical Society (APS)},
  author = {Dong,  M.Q. and Liu,  B. and Dai,  Z.H. and Guo,  Zhi-Xin and Xiang,  Hongjun and Gong,  Xin-Gao},
  year = {2026},
  month = mar 
}

@article{zhang2025crystal,
  title={Crystal-symmetry-paired spin--valley locking in a layered room-temperature metallic altermagnet candidate},
  author={Zhang, Fayuan and Cheng, Xingkai and Yin, Zhouyi and Liu, Changchao and Deng, Liwei and Qiao, Yuxi and Shi, Zheng and Zhang, Shuxuan and Lin, Junhao and Liu, Zhengtai and others},
  journal={Nat. Phys.},
  volume={21},
  number={5},
  pages={760--767},
  year={2025},
  publisher={Nature Publishing Group UK, London}
}

@article{hur2004electric,
  title={Electric polarization reversal and memory in a multiferroic material induced by magnetic fields},
  author={Hur, Namjung and Park, Soonyong and Sharma, Peter Anand and Ahn, JS and Guha, Sabyasachi and Cheong, Sang-Wook},
  journal={Nature},
  volume={429},
  number={6990},
  pages={392--395},
  year={2004},
  publisher={Nature Publishing Group UK London}
}

@article{stroppa2013hybrid,
  title={Hybrid improper ferroelectricity in a multiferroic and magnetoelectric metal-organic framework},
  author={Stroppa, Alessandro and Barone, Paolo and Jain, Prashant and Perez-Mato, Jean Manuel and Picozzi, Silvia},
  journal={Adv. Mater.},
  volume={25},
  number={16},
  pages={2284--2290},
  year={2013},
  publisher={Wiley Online Library}
}

@article{weng2016inversion,
  title={Inversion of ferrimagnetic magnetization by ferroelectric switching via a novel magnetoelectric coupling},
  author={Weng, Yakui and Lin, Lingfang and Dagotto, Elbio and Dong, Shuai},
  journal={Phys. Rev. Lett.},
  volume={117},
  number={3},
  pages={037601},
  year={2016},
  publisher={APS}
}

@article{katsura2005spin,
  title={Spin current and magnetoelectric effect in noncollinear magnets},
  author={Katsura, Hosho and Nagaosa, Naoto and Balatsky, Alexander V},
  journal={Phys. Rev. Lett.},
  volume={95},
  number={5},
  pages={057205},
  year={2005},
  publisher={APS}
}

@article{xu2026chemical,
  title={Chemical design of monolayer altermagnets},
  author={Xu, Runzhang and Gao, Yifan and Liu, Junwei},
  journal={Nat. Sci. Rev.},
  volume={13},
  number={2},
  pages={nwaf528},
  year={2026},
  publisher={Oxford University Press}
}

@article{tokunaga2010multiferroic,
  title={Multiferroic M-Type Hexaferrites with a Room-Temperature Conical State and Magnetically Controllable Spin Helicity},
  author={Tokunaga, Y and Kaneko, Y and Okuyama, D and Ishiwata, S and Arima, T and Wakimoto, S and Kakurai, K and Taguchi, Y and Tokura, Y},
  journal={Phys. Rev. Lett.},
  volume={105},
  number={25},
  pages={257201},
  year={2010},
  publisher={APS}
}

@article{Ding17p14956,
  doi = {10.1038/ncomms14956},
  year = 2017,
  month = {apr},
  publisher = {Springer Science and Business Media {LLC}},
  volume = {8},
  number = {1},
  pages = {14956},
  author = {Wenjun Ding and Jianbao Zhu and Zhe Wang and Yanfei Gao and Di Xiao and Yi Gu and Zhenyu Zhang and Wenguang Zhu},
  title = {Prediction of intrinsic two-dimensional ferroelectrics in {In$_2$Se$_3$} and other {III$_2$-VI$_3$} van der {Waals} materials},
  journal = {Nat. Commun.}
}

@article{Duan21p2316,
  doi = {10.1039/d1mh00939g},
  year = {2021},
  publisher = {Royal Society of Chemistry ({RSC})},
  volume = {8},
  number = {8},
  pages = {2316--2324},
  author = {Xu Duan and Jiawei Huang and Bin Xu and Shi Liu},
  title = {A two-dimensional multiferroic metal with voltage-tunable magnetization and metallicity},
  journal = {Mater. Horiz}
}

@article{Fei18p336,
  doi = {10.1038/s41586-018-0336-3},
  year = {2018},
  month = jul,
  publisher = {Springer Science and Business Media {LLC}},
  volume = {560},
  number = {7718},
  pages = {336--339},
  author = {Zaiyao Fei and Wenjin Zhao and Tauno A. Palomaki and Bosong Sun and Moira K. Miller and Zhiying Zhao and Jiaqiang Yan and Xiaodong Xu and David H. Cobden},
  title = {Ferroelectric switching of a two-dimensional metal},
  journal = {Nature}
}

@article{Kim16p68,
  doi = {10.1038/nature17628},
  year = {2016},
  month = apr,
  publisher = {Springer Science and Business Media {LLC}},
  volume = {533},
  number = {7601},
  pages = {68--72},
  author = {T. H. Kim and D. Puggioni and Y. Yuan and L. Xie and H. Zhou and N. Campbell and P. J. Ryan and Y. Choi and J.-W. Kim and J. R. Patzner and S. Ryu and J. P. Podkaminer and J. Irwin and Y. Ma and C. J. Fennie and M. S. Rzchowski and X. Q. Pan and V. Gopalan and J. M. Rondinelli and C. B. Eom},
  title = {Polar metals by geometric design},
  journal = {Nature}
}

@article{Kresse96p11169,
  author={Kresse, Georg and Furthm{\"u}ller, J{\"u}rgen},
  journal = {Phys. Rev. B},
  title   = {Efficient iterative schemes for $ab$ $initio$ total-energy calculations using a plane-wave basis set},
  year    = {1996},
  number  = {16},
  pages   = {11169-11186},
  volume  = {54}
}

@article{Kresse96p15,
  author={Kresse, Georg and Furthm{\"u}ller, J{\"u}rgen},
  journal = {Comput. Mater. Sci.},
  title   = {Efficiency of $ab$-$initio$ total energy calculations for metals and semiconductors using a plane-wave basis set},
  year    = {1996},
  pages   = {15-50},
  volume  = {6}
}

@Article{Blochi94p17953,
  author  = {Blochl, P E},
  journal = {Phys. Rev. B},
  title   = {Projector augmented-wave method},
  year    = {1994},
  pages   = {17953-17979},
  volume  = {50},
}

@Article{Perdew96p3865,
  author    = {Perdew, John P. and Burke, Kieron and Ernzerhof, Matthias},
  journal   = {Phys. Rev. Lett.},
  title     = {Generalized Gradient Approximation Made Simple},
  year      = {1996},
  month     = {Oct},
  pages     = {3865--3868},
  volume    = {77},
  doi       = {10.1103/PhysRevLett.77.3865},
  issue     = {18},
  numpages  = {0},
  publisher = {American Physical Society},
}

@Article{Zhou17p5508,
  author    = {Yu Zhou and Di Wu and Yihan Zhu and Yujin Cho and Qing He and Xiao Yang and Kevin Herrera and Zhaodong Chu and Yu Han and Michael C. Downer and Hailin Peng and Keji Lai},
  journal   = {Nano Lett.},
  title     = {Out-of-Plane Piezoelectricity and Ferroelectricity in Layered {$\alpha$-In$_2$Se$_3$} Nanoflakes},
  year      = {2017},
  month     = aug,
  number    = {9},
  pages     = {5508--5513},
  volume    = {17},
  doi       = {10.1021/acs.nanolett.7b02198},
  publisher = {American Chemical Society ({ACS})},
}

@Article{Anisimov91p943,
  author    = {Anisimov, Vladimir I and Zaanen, Jan and Andersen, Ole K},
  journal   = {Phys. Rev. B},
  title     = {Band theory and Mott insulators: {Hubbard $U$ instead of Stoner I}},
  year      = {1991},
  number    = {3},
  pages     = {943},
  volume    = {44},
  publisher = {APS},
}

@Article{Anisimov97p767,
  author    = {Anisimov, Vladimir I and Aryasetiawan, Ferdi and Lichtenstein, AI},
  journal   = {J. Phys. Condens. Matter},
  title     = {First-principles calculations of the electronic structure and spectra of strongly correlated systems: the {LDA+$U$} method},
  year      = {1997},
  number    = {4},
  pages     = {767},
  volume    = {9},
  publisher = {IOP Publishing},
}

@Article{Dudarev98p1505,
  author    = {Dudarev, SL and Botton, GA and Savrasov, SY and Humphreys, CJ and Sutton, AP},
  journal   = {Phys. Rev. B},
  title     = {Electron-energy-loss spectra and the structural stability of nickel oxide: An {LSDA+$U$} study},
  year      = {1998},
  number    = {3},
  pages     = {1505},
  volume    = {57},
  publisher = {APS},
}

@article{popoola2023formate,
 author={Popoola, Abduljelili and Ghosh, P. S. and Kingsland, Maggie and Kashikar, Ravi and DeTellem, D. and Xu, Yixuan and Ma, S. and Witanachchi, S. and Lisenkov, S. and Ponomareva, I.},
 title={First-principles property assessment of hybrid formate perovskites},
 journal={J. Chem. Phys.},
 volume={159},
 pages={074702},
 year={2023},
 doi={10.1063/5.0159526}
}

\newpage

\section*{Methods}
\textbf{First-principles calculations.}
First-principles density functional theory (DFT) calculations were performed using the Vienna \textit{ab initio} Simulation Package (VASP)~\cite{Kresse96p11169,Kresse96p15} with the Perdew--Burke--Ernzerhof (PBE) functional~\cite{Perdew96p3865} and projector augmented-wave (PAW) potentials~\cite{Blochi94p17953}.
Strong correlations in transition-metal $d$ orbitals were treated within the Dudarev DFT+$U$ scheme~\cite{Anisimov91p943,Anisimov97p767,Dudarev98p1505} with $U_{\rm eff}=2.42$~eV for Cr in Cr$_2$PAsO, $4.0$~eV for Fe in $\alpha$-Fe$_2$Se$_3$, $3.642$~eV for Zr in TeZr$_2$ and $7.2$~eV for Fe in $[\mathrm{C(NH_2)_3}]\mathrm{Fe(HCOO)_3}$.
A vacuum layer thicker than 15~\AA{} was applied along the $z$ direction for all two-dimensional monolayers. We used a plane-wave cut-off energy of 600~eV and a $\Gamma$-centred $15\times 15\times 1$ Monkhorst--Pack $k$-point mesh for the monolayer reference cells.
Both the lattice parameters and internal atomic positions were fully optimized until the total electronic energy converged to $10^{-7}$ eV and the force on each atom was less than $10^{-3}$ eV/\AA.
To accommodate the $X$-point soft-mode distortion in $\mathrm{Cr_2PAsO}$, multiferroic energies and magnetic moments were evaluated in the $2\times 2$ ferroelastic supercell (20 atoms). For the polar metallic monolayer $\alpha\text{-}\mathrm{Fe_2Se_3}$, a dipole correction along $z$ was applied and the out-of-plane polarization was computed directly by integrating the neutral-slab charge density per unit area.
Phonon dispersions, thermal stability and minimum-energy switching pathways were evaluated using Phonopy~\cite{phonopy-phono3py-JPSJ}, \textit{ab initio} molecular dynamics (AIMD) and the nudged elastic band (NEB) method~\cite{mills1994quantum}, respectively, and structures were visualized with VESTA~\cite{momma2011vesta}.
Supplementary Information Sect.~VI gives further computational details and site-projected moments for Cr$_2$PAsO and $\alpha$-Fe$_2$Se$_3$.

\textbf{Symmetry classification and Landau modelling.}
Symmetry-allowed homogeneous trilinear invariants and symmetry-lowering pathways across all 122 magnetic point groups were systematically derived from crystallographic parent representations and magnetic subgroup analysis. In the generalized Landau model, equilibrium phase boundaries were determined by global free-energy minimization, while quasi-static hysteresis loops and multi-state stability diagrams were computed via sequential BFGS branch-following continuation verified by Hessian stability checks. Complete group-theoretic lookup tables, invariant tensors, numerical algorithms and simulation parameters are provided in Supplementary Information Sects.~II, IV and V.

\clearpage
\setcounter{table}{0}
\renewcommand{\thetable}{\arabic{table}}
\refstepcounter{table}\label{ed:mpg}
\section*{Extended Data Table~\thetable}

\begingroup
\linespread{1}\selectfont
\noindent\textbf{Moment-compatible magnetic subgroups from compensated AFM parents.}
The table lists subgroups $K$ reached from all 59 strictly compensated non-grey magnetic point groups $H$ (by catalogue number) via homogeneous polarization and strain channels (Supplementary Table~SI).
Dashes mark the six parents requiring chiral polarization, ferroaxial rotations or higher-rank distortions at trilinear order (Supplementary Sect.~II.H).
\par\medskip
{\setlength{\tabcolsep}{2pt}\renewcommand{\arraystretch}{1.00}\footnotesize
\noindent
\begin{minipage}[t]{.48\linewidth}
\centering
\begin{tabular*}{\linewidth}[t]{@{\extracolsep{\fill}}rll@{}}
\toprule
\textbf{No.} & \textbf{Parent $H$} & \textbf{Subgroups $K$}\\
\midrule
5 & $\bar{1}'$ & $1$\\
14 & $2'/m$ & $1,\, 2',\, m$\\
15 & $2/m'$ & $1,\, 2,\, m'$\\
17 & $222$ & $1,\, 2$\\
20 & $mm2$ & $1,\, 2,\, m$\\
\addlinespace[1.8pt]
24 & $mmm$ & $\bar{1},\, 2/m$\\
26 & $m'mm$ & $1,\, m,\, m',\, m'm2'$\\
28 & $m'm'm'$ & $1,\, m',\, m'm'2$\\
31 & $4'$ & $1,\, 2$\\
34 & $\bar{4}'$ & $1,\, 2$\\
\addlinespace[1.8pt]
37 & $4'/m$ & $\bar{1},\, 2/m$\\
38 & $4/m'$ & $1,\, m',\, 4$\\
39 & $4'/m'$ & $1,\, m'$\\
40 & $422$ & $1,\, 2$\\
42 & $4'22'$ & $1,\, 2,\, 2',\, 2'2'2$\\
\addlinespace[1.8pt]
44 & $4mm$ & $1,\, m$\\
46 & $4'm'm$ & $1,\, 2,\, m,\, m',\, m'm'2$\\
48 & $\bar{4}2m$ & $1,\, 2,\, m$\\
50 & $\bar{4}'2'm$ & $1,\, 2,\, 2',\, m,\, 2'2'2$\\
51 & $\bar{4}'2m'$ & $1,\, 2,\, m',\, m'm'2$\\
\addlinespace[1.8pt]
53 & $4/mmm$ & $\bar{1},\, 2/m$\\
55 & $4/m'mm$ & $1,\, m,\, m',\, m'm2'$\\
56 & $4'/mm'm$ & $\bar{1},\, 2/m,\, 2'/m',\, m'm'm$\\
57 & $4'/m'm'm$ & $1,\, m,\, m',\, m'm2',\, m'm'2$\\
59 & $4/m'm'm'$ & $1,\, m',\, m'm'2,\, 4m'm'$\\
\addlinespace[1.8pt]
64 & $\bar{3}'$ & $1,\, 3$\\
65 & $32$ & $1,\, 2$\\
68 & $3m$ & $1,\, m$\\
71 & $\bar{3}m$ & $\bar{1},\, 2/m$\\
73 & $\bar{3}'m$ & $1,\, 2',\, m$\\
\bottomrule
\end{tabular*}
\end{minipage}\hfill
\begin{minipage}[t]{.48\linewidth}
\centering
\begin{tabular*}{\linewidth}[t]{@{\extracolsep{\fill}}rll@{}}
\toprule
\textbf{No.} & \textbf{Parent $H$} & \textbf{Subgroups $K$}\\
\midrule
74 & $\bar{3}'m'$ & $1,\, 2,\, m',\, 3m'$\\
78 & $6'$ & $1,\, 2'$\\
81 & $\bar{6}'$ & $1,\, m'$\\
84 & $6'/m$ & \textemdash\\
85 & $6/m'$ & $1,\, m',\, 6$\\
\addlinespace[1.8pt]
86 & $6'/m'$ & $\bar{1},\, 2'/m'$\\
87 & $622$ & $1,\, 2$\\
89 & $6'22'$ & $1,\, 2,\, 2',\, 2'2'2$\\
91 & $6mm$ & $1,\, m$\\
93 & $6'mm'$ & $1,\, 2',\, m,\, m',\, m'm2'$\\
\addlinespace[1.8pt]
95 & $\bar{6}m2$ & $1,\, 2,\, m$\\
97 & $\bar{6}'m'2$ & $1,\, 2,\, m',\, m'm'2$\\
98 & $\bar{6}'m2'$ & $1,\, 2',\, m,\, m',\, m'm2'$\\
100 & $6/mmm$ & $\bar{1},\, 2/m$\\
102 & $6/m'mm$ & $1,\, m,\, m',\, m'm2'$\\
\addlinespace[1.8pt]
103 & $6'/mmm'$ & \textemdash\\
104 & $6'/m'mm'$ & $\bar{1},\, 2/m,\, 2'/m',\, m'm'm$\\
106 & $6/m'm'm'$ & $1,\, m',\, m'm'2,\, 6m'm'$\\
107 & $23$ & $1,\, 2,\, 3$\\
109 & $m\bar{3}$ & $\bar{1},\, 2/m,\, \bar{3}$\\
\addlinespace[1.8pt]
111 & $m'\bar{3}'$ & $1,\, m',\, m'm'2,\, 3$\\
112 & $432$ & \textemdash\\
114 & $4'32'$ & $1,\, 2,\, 2',\, 2'2'2,\, 32'$\\
115 & $\bar{4}3m$ & \textemdash\\
117 & $\bar{4}'3m'$ & $1,\, 2,\, m',\, m'm'2,\, 3m'$\\
\addlinespace[1.8pt]
118 & $m\bar{3}m$ & \textemdash\\
120 & $m'\bar{3}'m$ & \textemdash\\
121 & $m\bar{3}m'$ & $\bar{1},\, 2/m,\, 2'/m',\, m'm'm,\, \bar{3}m'$\\
122 & $m'\bar{3}'m'$ & $1,\, m',\, m'm'2,\, 4m'm',\, 3m'$\\
\bottomrule
\end{tabular*}
\end{minipage}
\par}
\endgroup

\setcounter{figure}{0}

\clearpage
\refstepcounter{figure}\label{ed:design}
\section*{Extended Data Fig.~\thefigure}

\begingroup
\linespread{1}\selectfont
\noindent\makebox[\linewidth]{\includegraphics[width=\linewidth,height=.5\textheight,keepaspectratio]{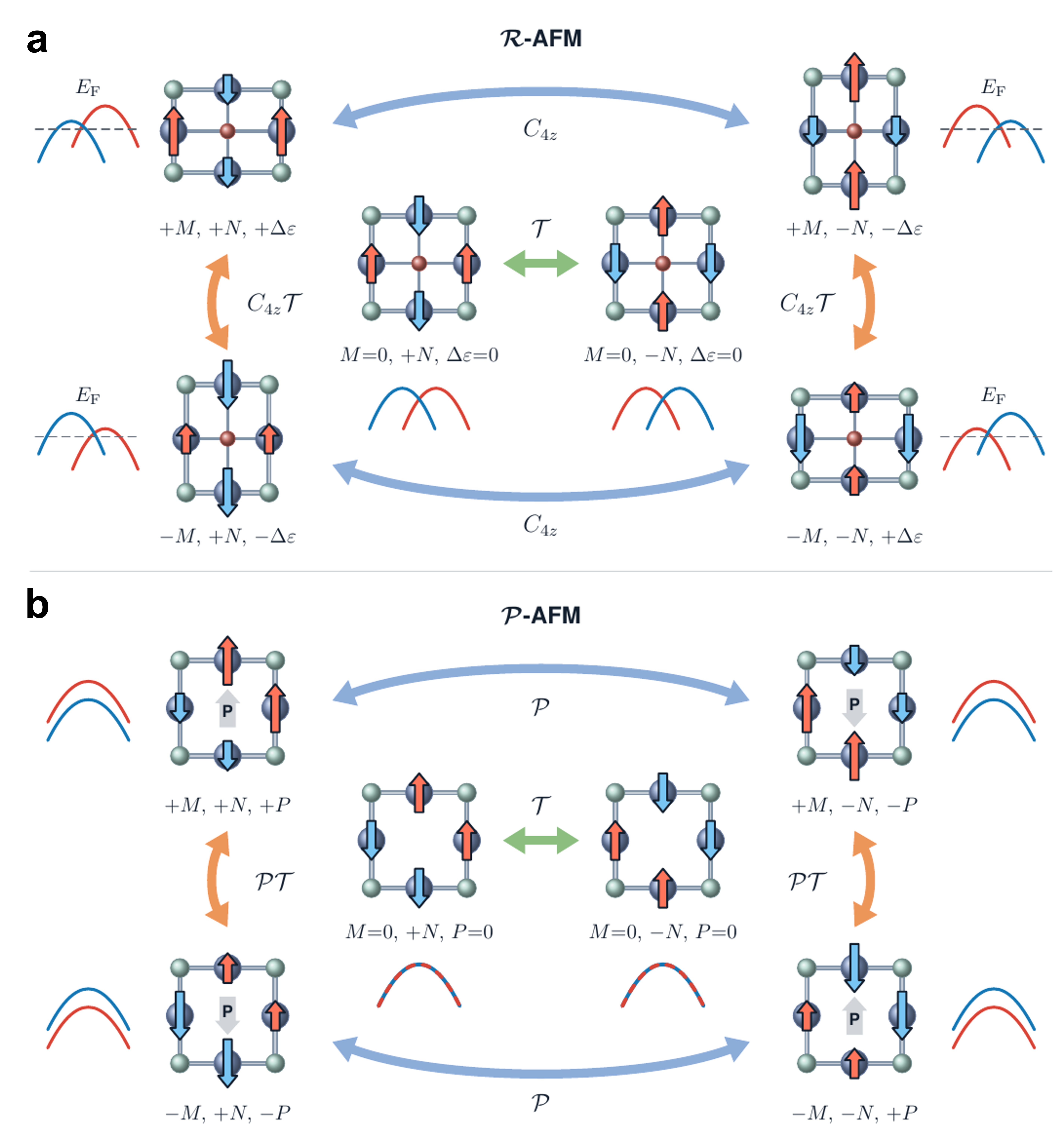}}\par
\medskip
\noindent\textbf{Design principles for Type-D multiferroics.}
\textbf{a}, $\mathcal R$-AFM magnetoelastic channel. Orthorhombic strain $\Delta\varepsilon$ breaks the fourfold rotation $C_{4z}$ that exchanges the magnetic sublattices.
\textbf{b}, $\mathcal P$-AFM magnetoelectric channel. Polarization $\mathbf P$ breaks the inversion symmetry $\mathcal P$ that exchanges the magnetic sublattices.
The two compensated AFM states at the centre of each panel are related by time reversal $\mathcal T$. Ferroic distortion yields four degenerate states with locked $\operatorname{sgn}(MN\Phi)$ ($\Phi=\Delta\varepsilon$ or $P$). Red and blue curves denote opposite spin channels and $E_{\rm F}$ marks the Fermi level. Vertical arrows ($C_{4z}\mathcal T$ in \textbf{a}, $\mathcal P\mathcal T$ in \textbf{b}) reverse $\Phi$ and $M$ at fixed $N$. Horizontal arrows ($C_{4z}$ in \textbf{a}, $\mathcal P$ in \textbf{b}) reverse $\Phi$ and $N$ at fixed $M$.
\par
\endgroup

\clearpage
\refstepcounter{figure}\label{ed:te}
\section*{Extended Data Fig.~\thefigure}

\begingroup
\linespread{1}\selectfont
\noindent\makebox[\linewidth]{\includegraphics[width=\linewidth,height=.47\textheight,keepaspectratio]{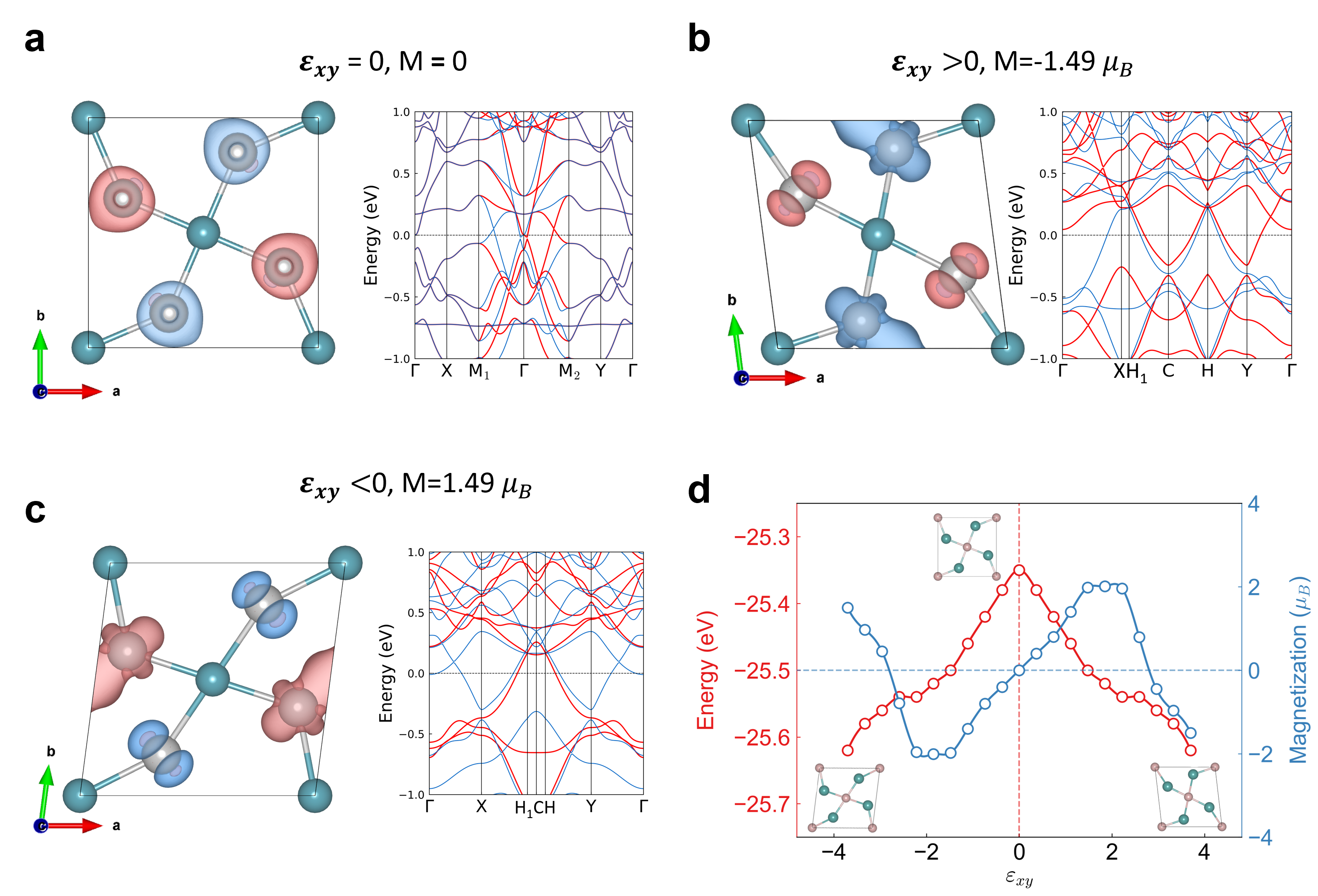}}\par
\medskip
\noindent\textbf{Shear-induced magnetization in $\mathrm{TeZr_2}$.}
\textbf{a}, Structure, spin-density isosurfaces and spin-resolved bands of the tetragonal parent ($P4/mbm$, $D_{4h}$; $\varepsilon_{xy} = 0$, $M = 0$; Te, dark green; Zr, grey; red/blue, opposite spins).
\textbf{b},\,\textbf{c}, Opposite shear variants ($\varepsilon_{xy} > 0$ and $< 0$) at fixed $N$, yielding spin-polarized bands and $M_z = -1.49$ and $+1.49~\mu_{\mathrm{B}}$ per six-atom cell, respectively.
\textbf{d}, Total energy (red) and $M_z$ (blue) along a linear structural interpolation without NEB optimization ($\varepsilon_{xy}$ in \%). At fixed $N_z$, symmetry-related structures obey $M_z(-\varepsilon_{xy})=-M_z(\varepsilon_{xy})$.

In the parent point group $D_{4h}$, the trilinear terms for this branch ($N_z \sim B_{1g}$; SI, Sect. III.A) are
\[
 F_{\rm tri}=\lambda_1N_z(M_x\varepsilon_{yz}+M_y\varepsilon_{xz})
              +\lambda_2M_zN_z\varepsilon_{xy}.
\]
For out-of-plane spins, only the second term survives. At fixed $N_z$, the two shear variants have opposite $M_z$. For the two endpoints we used collinear calculations without spin--orbit coupling, a 600~eV plane-wave cut-off, a $\Gamma$-centred $12\times12\times1$ $k$-point mesh and $U_{\rm eff}=3.642$~eV for Zr $4d$ states.
\par
\endgroup

\clearpage
\refstepcounter{figure}\label{ed:mof}
\section*{Extended Data Fig.~\thefigure}

\begingroup
\linespread{1}\selectfont
\noindent\makebox[\linewidth]{\includegraphics[width=\linewidth,height=.41\textheight,keepaspectratio]{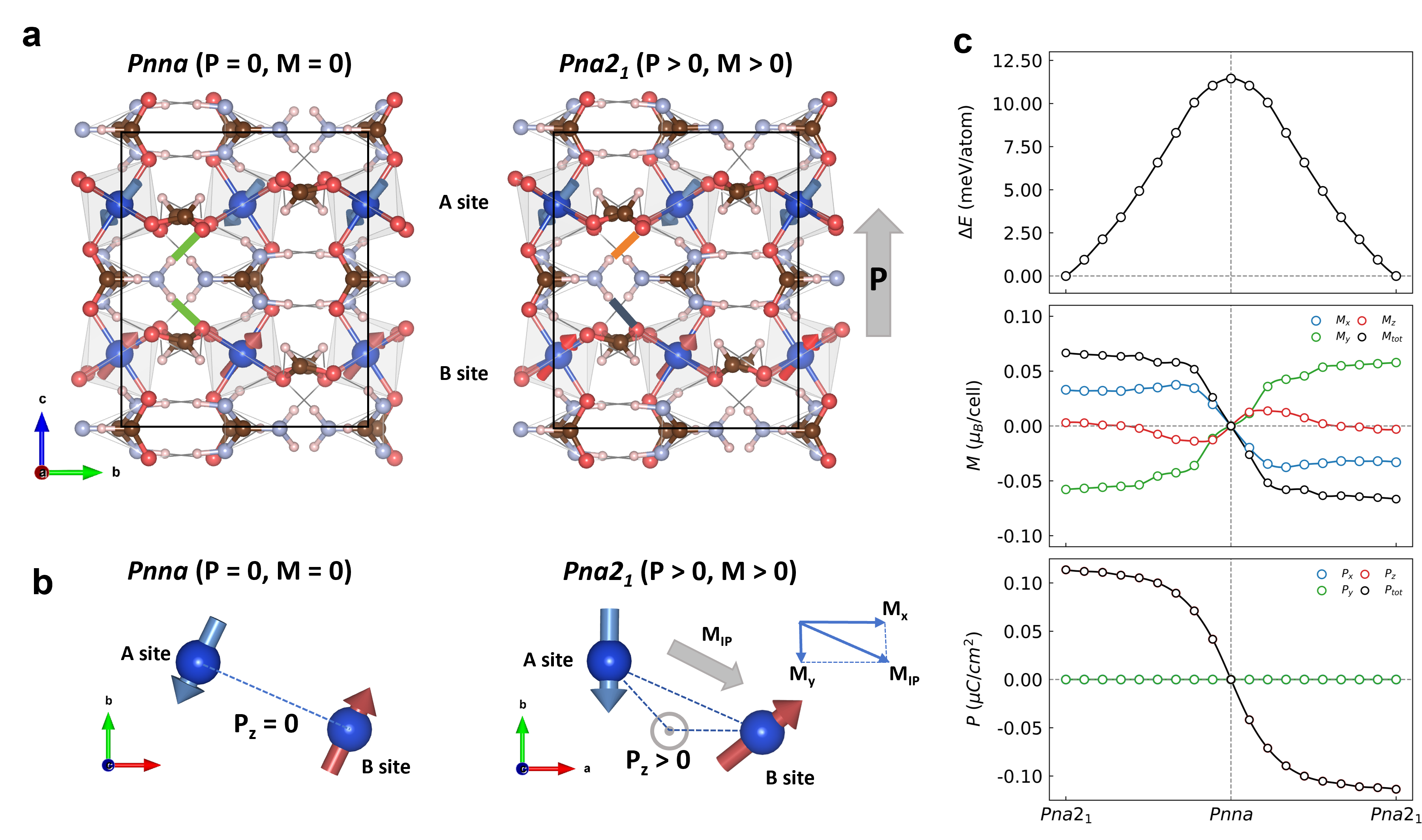}}\par
\medskip
\noindent\textbf{Polarization and spin canting in an Fe metal--organic framework.}
\textbf{a}, Nonpolar $Pnna$ ($P = 0$, $M = 0$) and polar $Pna2_1$ ($P > 0$, $M > 0$) crystal structures of Fe metal--organic framework ($[\mathrm{C(NH_2)_3}]\mathrm{Fe(HCOO)_3}$)~\cite{stroppa2013hybrid}, where uniform $1.81~\text{\AA}$ $\mathrm{O}-\mathrm{NH_2}$ hydrogen-bonding contacts split into alternating $1.91$ and $1.82~\text{\AA}$ contacts across the polar transition.
\textbf{b}, Schematic in-plane spin projections illustrating polarization-driven spin canting and the emergent in-plane magnetization $\mathbf{M}_{\mathrm{IP}}$.
\textbf{c}, First-principles evolution of relative energy ($\Delta E$), magnetization components ($M_x$, $M_y$, $M_z$ and signed branch amplitude $M_{\mathrm{tot}}$) and electric polarization ($\mathbf{P}$) along the $Pna2_1 \to Pnna \to Pna2_1$ switching pathway (barrier $\approx 11~\mathrm{meV~atom^{-1}}$), showing correlated reversal of $\mathbf{M}$ and $\mathbf{P}$.

The structural transition lowers the orthorhombic point group from $mmm$ to $mm2$, where inversion-odd magnetic representations ($B_{2u}$ and $B_{3u}$ in Supplementary Sect.~II.D, Eqs.~26--27) allow $M_x N_y P_z$ and $M_y N_x P_z$ invariants with independent coefficients. In an isotropic antisymmetric limit, such couplings reduce to the Dzyaloshinskii--Moriya-like scalar triple product $$\lambda\,\mathbf{M}\cdot(\mathbf{N}\times\mathbf{P}) = -2\lambda\,\mathbf{P}\cdot(\mathbf{M}_A\times\mathbf{M}_B)$$ for $\mathbf{M} = \mathbf{M}_A + \mathbf{M}_B$ and $\mathbf{N} = \mathbf{M}_A - \mathbf{M}_B$, demonstrating how relativistic canting multiferroics are encompassed within the trilinear framework. Calculations for the 92-atom cell included non-collinear magnetism with spin--orbit coupling, a $400~\mathrm{eV}$ cut-off, a $4\times 3\times 4$ Monkhorst--Pack $k$-point mesh, $U_{\mathrm{eff}} = 7.2~\mathrm{eV}$ on Fe $3d$ orbitals (consistent with linear-response estimates for hybrid formates~\cite{popoola2023formate}), and Berry-phase evaluation of the electronic polarization.
\par
\endgroup
\end{document}